\documentclass[longauth]{aa}

\usepackage{amsmath,amssymb}
\usepackage[utf8]{inputenc}
\usepackage{xcolor}
\DeclareUnicodeCharacter{223C}{\textasciitilde}
\newcommand{\sersic}{{S\'{e}rsic}}
\newcommand{\angs}{$\mathring{\mathrm{A}}$}

\newcommand{\ha}{\mbox{H$\alpha$}}
\newcommand{\hb}{\mbox{H$\beta$}}
\newcommand{\oiii}{[O\,{\sc iii}]}

\usepackage{hyperref}
\usepackage{placeins}

\begin{document}

    \title{The Launch Zone of a Quasar Outflow: Spatially Resolved Gas Dynamics Down to 0.1~pc at $z\sim3$}

    \author{
        GRAVITY+ Collaboration\thanks{GRAVITY+ is developed in a collaboration by the Max Planck Institute for extraterrestrial Physics, the Institut national des sciences de l'Univers du CNRS (INSU) with its institutes LIRA~/~Paris Observatory-PSL, IPAG~/~Grenoble Observatory, Lagrange~/~C\^ote d'Azur Observatory and CRAL~/~Lyon Observatory, the Max Planck Institute for Astronomy, the University of Cologne, the CENTRA - Centro de Astrof\'{\i}sica e Gravita\c c\~ao, the University of Southampton, the Katholieke Universiteit Leuven, University College Dublin, Universidad Nacional Aut\'onoma de M\'exico and the European Southern Observatory. \newline Corresponding author: Ruancun Li (\href{mailto:liruancun@mpe.mpg.de}{liruancun@mpe.mpg.de})}:
        K.~Abd~El~Dayem\inst{2}
        \and R.~Abuter\inst{7}
        \and N.~Aimar\inst{6,10}
        \and A.~Berdeu\inst{7,2}
        \and J.-P.~Berger\inst{5}
        \and G.~E.~V.~Blomfield\inst{1}
        \and G.~Bourdarot\inst{1}
        \and W.~Brandner\inst{3}
        \and M.~Bucks\inst{1,11}
        \and Y.~Cao\inst{1}
% ...
    }
    \authorrunning{GRAVITY+ Collaboration}
    \titlerunning{The launch zone of a quasar outflow: gas dynamics down to 0.1~pc at $z\sim3$}

    \institute{
        Max Planck Institute for extraterrestrial Physics, Giessenbachstra{\ss}e~1, 85748 Garching, Germany
        \and LIRA, Observatoire de Paris, Universit\'e PSL, Sorbonne Universit\'e, Universit\'e Paris Cit\'e, CY Cergy Paris Universit\'e, CNRS, 92190 Meudon, France
        \and Max Planck Institute for Astronomy, K\"onigstuhl 17, 69117 Heidelberg, Germany
        \and $1^{\rm st}$ Institute of Physics, University of Cologne, Z\"ulpicher Stra{\ss}e 77, 50937 Cologne, Germany
        \and Univ. Grenoble Alpes, CNRS, IPAG, 38000 Grenoble, France
        \and Faculdade de Engenharia, Universidade do Porto, rua Dr. Roberto Frias, 4200-465 Porto, Portugal
        \and European Southern Observatory, Karl-Schwarzschild-Stra{\ss}e 2, 85748 Garching, Germany
        \and European Southern Observatory, Casilla 19001, Santiago 19, Chile
        \and Departments of Physics and Astronomy, Le Conte Hall, University of California, Berkeley, CA 94720, USA
        \and CENTRA - Centro de Astrof\'{\i}sica e Gravita\c c\~ao, IST, Universidade de Lisboa, 1049-001 Lisboa, Portugal
        \and Department of Physics, Technical University Munich, James-Franck-Stra{\ss}e 1, 85748 Garching, Germany
% ...
}

\abstract{How luminous quasars launch galactic outflows from their inner accretion regions remains hidden behind conventional resolution limits. Using VLTI/GRAVITY+ interferometry of the $z=3.30$ quasar J0351$-$1219, we resolve narrow-line gas down to parsec scales and broad-line gas down to $0.1$~pc---a resolution previously unattained for \oiii\ even in nearby Seyferts. Spectro-astrometry reveals a 3.2~pc red--blue photocenter separation in \oiii, nearly eight times that of broad \hb, while visibility amplitudes peak in extent on the blue wing. Joint dynamical modeling decomposes \oiii\ into two zones: a compact rotating disk (mean radius 7.1~pc, 34\% of the nuclear flux) driving the ordered velocity gradient, and an asymmetric biconical outflow (66\%, obscured receding cone) launching at 1.3~pc and decelerating from $\sim3900$ to $\sim960\,\mathrm{km\,s^{-1}}$ at 100~pc. This hierarchy reflects a continuous disk--wind transition from a rotation-dominated launch zone to an outflow-dominated regime at larger radii, while an eccentric ($e\simeq0.49$) disk explains the 3.8~pc centroid offset of the rotating component. The joint fit yields $M_{\rm BH}=1.86^{+0.59}_{-0.45}\times10^8\,M_\odot$ ($L_{\rm bol}/L_{\rm Edd}\simeq18$) and a near-Keplerian inner rotation curve limiting the mass within 10~pc to $1.97\times10^8\,M_\odot$ ($<4.0\times10^8\,M_\odot$ at 95\% credibility). This forces standard gas- and radiation-pressure $\alpha$ disks to truncate within $\lesssim0.03$ and $\lesssim0.13$~pc, respectively, while permitting magnetically or turbulently supported disks. At 1.5~pc, the ionized outflow rate ($24$--$62\,M_\odot\,\mathrm{yr^{-1}}$) rivals or exceeds the accretion rate ($33\,M_\odot\,\mathrm{yr^{-1}}$), showing that GRAVITY+ can directly map quasar feedback near its launch zone at cosmic noon.}


\maketitle
\nolinenumbers

\section{Introduction}
\label{sec:sec1}

The rapid growth of supermassive black holes (BHs) in the early Universe requires a copious supply of cold gas channeled into the central parsecs of their host galaxies \citep{Hopkins2010MNRAS,Alexander2012NewAR}. Yet some of the earliest known quasars are already expelling gas at an appreciable fraction of the speed of light. The $z=7.642$ quasar J0313$-$1806, for instance, harbors a BH of $(1.6\pm0.4)\times10^9\,M_\odot$ only $\sim670$~Myr after the Big Bang, while broad absorption troughs in its rest-frame ultraviolet spectrum reveal an outflow reaching $\sim0.2c$ \citep{Wang2021ApJL}. If the mass loss in these winds rivals or exceeds the BH accretion rate, sustaining a luminous quasar phase demands a substantially larger circumnuclear inflow than inferred from the bolometric luminosity and radiative efficiency alone. On galactic scales, the capacity of an active galactic nucleus (AGN) to regulate star formation hinges on how efficiently its nuclear wind couples energy and momentum to the surrounding interstellar medium \citep{Silk1998AA,Fabian2012ARAA,FaucherGiguere2012MNRAS,King2015ARAA}.

The strong forbidden \oiii\ $\lambda5007$ line has long served as a primary tracer of narrow-line region (NLR) kinematics from nuclear to galactic scales \citep[e.g.,][]{Heckman1981ApJ,Whittle1985MNRAS,Crenshaw2000AJ,Veilleux2005ARAA,Kraemer2008ApJ,StorchiBergmann2010MNRAS,Fischer2013ApJS,Liu2013MNRAS,Harrison2014MNRAS,Carniani2015AA,Leung2017ApJ}. Using the Near-Infrared Spectrograph aboard the \textit{James Webb Space Telescope} (JWST), \citet{Liu2026Nature} detected extreme kiloparsec-scale outflows in 6 of 27 luminous quasars at $z\simeq5$--6---a detection fraction more than $3.9$ times higher than in their comparison sample at $z\simeq1.5$--3.5, with velocities reaching $\sim8400\,\mathrm{km\,s^{-1}}$. In the $z>6$ quasar J1146$+$0124, \citet{Phillips2026ApJ} found that the pronounced \oiii\ blueshift visible in the integrated spectrum vanishes once the extended emission is isolated, suggesting that the fastest ionized gas is confined within $\sim1.1$~kpc of the nucleus.

A wind traveling at $1000\,\mathrm{km\,s^{-1}}$ traverses the central 10~pc in $\sim10^4$~yr, whereas over the $\sim10^6$~yr required to reach 1~kpc it can entrain a substantial mass of host interstellar gas \citep{FaucherGiguere2012MNRAS}. Consequently, even a precise measurement of the kiloparsec-scale mass outflow rate cannot by itself establish what fraction of the nuclear inflow is ejected near the launch zone. The extent of the fastest gas also bears directly on estimates of the wind power. For an ionized gas mass $M_\mathrm{ion}$ moving at characteristic velocity $v$ across a radius $R$, the flow-time-averaged kinetic power scales as $\dot{E}_\mathrm{kin}\simeq M_\mathrm{ion}v^3/(2R)$ \citep[e.g.,][]{Carniani2015AA,Harrison2018NatAs}. If the fastest gas resides close to the nucleus, assigning its velocity to the entire extended nebula can severely overestimate the galactic-scale kinetic power \citep{Husemann2016AA}.

Closer to the BH, even the dynamical origin of the \oiii\ line width becomes ambiguous. At a radius of 10~pc around a $10^9\,M_\odot$ BH, the Keplerian circular velocity reaches $\sim660\,\mathrm{km\,s^{-1}}$, so that orbital motion alone can broaden \oiii\ substantially if the emission arises on parsec scales. From multi-decade monitoring of NGC~5548, \citet{Peterson2013ApJ} inferred a characteristic \oiii\ radius of only 1--3~pc, consistent with virialized kinematics. In NGC~4151, spatially resolved spectroscopy reveals both rotation in the host disk and radial outflow along the ionization cones \citep{Crenshaw2000AJ,StorchiBergmann2010MNRAS}, while spatial variations in intervening nuclear absorbers modulate the ionizing radiation field \citep{Kraemer2008ApJ} and can displace the line photocenter from the continuum. At $z\simeq3.3$, however, even $0\farcs1$ angular resolution blends emission across the central $\sim770$~pc.

GRAVITY+ at the Very Large Telescope Interferometer (VLTI) uniquely provides the sensitivity and $\sim10~\mu$as spectro-astrometric precision needed to resolve \hb\ and \oiii\ kinematics on parsec scales in the luminous quasar J0351$-$1219 ($z=3.29764$, where 1~pc subtends $130~\mu$as; Section~\ref{sec:sec2}). GRAVITY first resolved rotation in the broad-line region (BLR) of 3C~273 \citep{GravityCollaboration2018_3C273}. At $z=2.325$, \citet{Abuter2024Natur} measured a $37\pm12~\mu$as separation between the red and blue photocenters of broad \ha\ in SDSS~J0920$+$0657. More recently, GRAVITY+ observations of broad \hb\ and H$\gamma$ in SMSS~J0529$-$4351 at $z\simeq4$ revealed a prominent BLR outflow and yielded the highest-redshift BH mass measurement from spatially resolved BLR kinematics \citep{GravityPlus2026J0529}. Here we extend these studies to the inner NLR. Simultaneous $K$-band observations of \hb\ and the \oiii\ doublet allow us to measure the spatial extent and photocenter of the emission at each velocity.

Sections~\ref{sec:sec2} and \ref{sec:sec3} describe the observations and the kinematic signatures of the ionized gas. We present the dynamical model in Section~\ref{sec:sec4} and the BH mass determination in Section~\ref{sec:sec5}. We discuss nuclear gas dynamics, feedback, and narrow-line variability in Section~\ref{sec:sec6} and summarize our conclusions in Section~\ref{sec:sec7}. Appendices~\ref{sec:fitdata} and \ref{app:fullfit} give the visibility formalism, posterior distributions, and comparison models. We adopt a flat $\Lambda$CDM cosmology with $\Omega_\mathrm{m}=0.308$, $\Omega_\Lambda=0.692$, and $H_0=67.8\,\mathrm{km\,s^{-1}\,Mpc^{-1}}$ \citep{Planck2016AA}.

\section{Observations}
\label{sec:sec2}

We observed J0351$-$1219 with VLTI/GRAVITY \citep{grav17} in the dual-field wide mode developed for GRAVITY-wide \citep{grav22}, assisted by the upgraded adaptive-optics (AO) modules of the GRAVITY+ pathfinder \citep{grav25} (ESO programme 116.28RK). By coherently combining light from the four 8.2~m Unit Telescopes (UTs), GRAVITY enables milliarcsecond-scale interferometry and spectro-astrometry at the $\sim10~\mu$as level.

We observed on two nights, 2025 November 5 and 2026 January 31, under typical Paranal conditions (500~nm zenith seeing of $0\farcs56$--$0\farcs90$ and coherence time $\tau_0=3.4$--5.2~ms). We employed the MEDIUM spectral-resolution mode ($R\simeq500$) in the wide-band configuration, combining both linear polarizations, with the science target and off-axis fringe-tracking natural guide star (NGS) separated by $>2\arcsec$. Adaptive-optics correction on the science target was provided by the GRAVITY+ laser guide star (LGS) system, while the off-axis NGS served as the interferometric phase reference. In total, we acquired 12 exposures amounting to $\approx1.4$~hr of on-source integration.

We reduced the raw exposures with the GRAVITY instrument pipeline (\texttt{v1.7.0b1}) to extract the spectrum, differential squared visibility amplitudes, and differential phases across all six baselines. Following Appendix~A of \citet{gra20sha}, we further corrected for wavelength-dependent phase and amplitude distortions induced by atmospheric dispersion in the non-vacuum delay lines using updated dispersion models calibrated from GRAVITY-wide observations. Although this prescription does not explicitly track small delay-line excursions during fringe tracking, it is fully adequate for the present data set.

Before combining the exposures, we corrected each spectrum for telluric absorption and removed smooth instrumental trends from the interferometric observables. For each exposure and UT, we used \texttt{pymolfit} to fit the atmospheric transmission across the $K$ band, allowing the column densities of $\mathrm{H_2O}$, $\mathrm{CO_2}$, $\mathrm{CH_4}$, and $\mathrm{N_2O}$, the local continuum, the wavelength zero point, and the width of the instrumental line-spread function to vary. We divided each spectrum by the best-fit transmission. To preserve the line signals, we excluded the \hb\ and \oiii\ windows when fitting the interferometric continua. After sigma clipping the time series for each baseline and continuum channel, we divided $|V|^2$ by a low-order polynomial and subtracted a continuum model derived from principal component analysis of the differential phases. We retained 43 of the 48 frames.

We calibrated the spectra of the two nights independently, used the spectrophotometric calibrator observed on the second night to set their relative flux scale, and averaged the two nights with equal weight.

\begin{figure}
\centering
\includegraphics[width=\columnwidth]{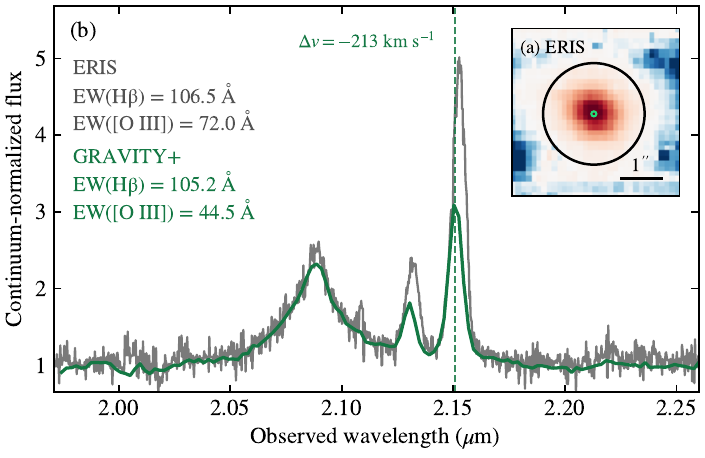}
\caption{Continuum-normalized $K$-band spectra of J0351$-$1219 from GRAVITY (green) and ERIS (gray) in panel (b), with the central third of the ERIS continuum image shown in panel (a). Overlaid circles mark the ERIS extraction aperture (black) and the 100~mas GRAVITY science fiber (green); negative residuals (blue) stem from background subtraction of dithered exposures. Broad \hb\ equivalent widths match between the two apertures, whereas \oiii\ is weaker and blueshifted ($\Delta v\approx-213\,\mathrm{km\,s^{-1}}$; green dashed line) inside the smaller GRAVITY fiber.}
\label{fig:gpspec}
\end{figure}

To evaluate aperture losses in the $\sim100$~mas GRAVITY science fiber, we compared our combined spectrum against an independent $K$-band spectrum of J0351$-$1219 obtained with VLT/ERIS (Figure~\ref{fig:gpspec}), from which we measure a monochromatic optical continuum luminosity of $\log\,(\lambda L_{5100}/\mathrm{erg\,s^{-1}})=46.62$. The two apertures yield similar broad-\hb\ equivalent widths, as expected for a compact BLR (Figure~\ref{fig:gpspec}b). The smaller GRAVITY aperture, which subtends $\approx0.75$~kpc, yields a lower \oiii\ equivalent width and a centroid blueshifted by $\approx213\,\mathrm{km\,s^{-1}}$ relative to ERIS. Thus, the relative contributions of the approaching and receding gas change with aperture.

\begin{figure*}[t]
\centering
\includegraphics[width=\textwidth]{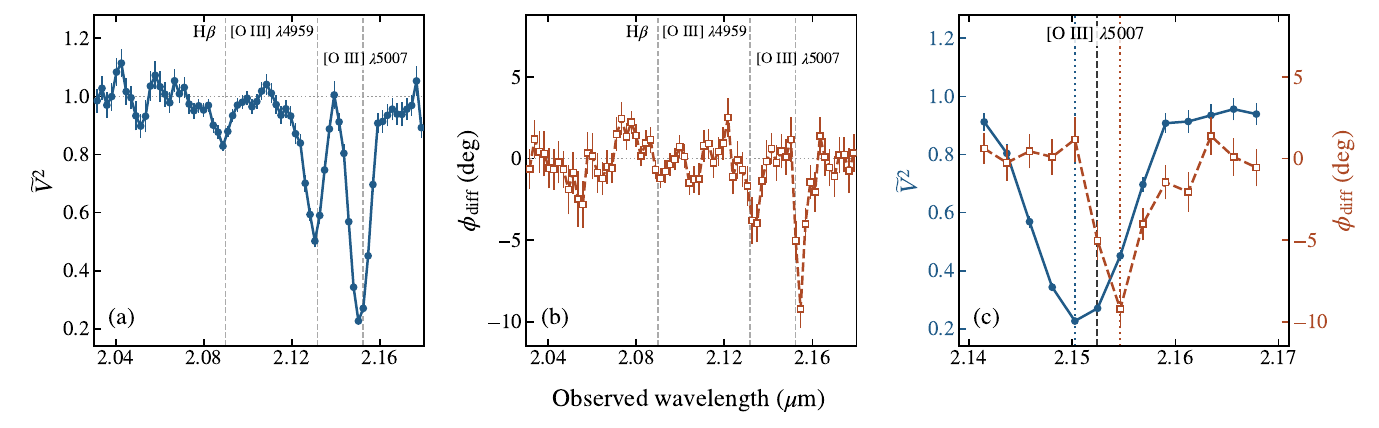}
\caption{Stacked GRAVITY+ interferometric observables of J0351$-$1219 across the four longest baselines (UT4--UT3, UT4--UT2, UT4--UT1, and UT3--UT1), combined at each channel with inverse-variance weights. Panels (a) and (b) show the continuum-normalized squared visibility $\widetilde{V}^2$ and differential phase $\phi_{\rm diff}$, respectively; error bars denote formal uncertainties assuming independent baselines, and vertical gray dashed lines mark systemic \hb\ and the \oiii\ doublet. Panel (c) overlays $\widetilde{V}^2$ (blue circles, left axis) and $\phi_{\rm diff}$ (orange squares, right axis) across \oiii\ $\lambda5007$, with the black dashed line indicating systemic velocity and colored dotted lines marking the offset sampled minima of the two observables.}
\label{fig:gpdata}
\end{figure*}

The interferometric observables reveal a further difference between the two wings of \oiii\ $\lambda5007$ (Figure~\ref{fig:gpdata}). The continuum-normalized squared visibility reaches a minimum of $\widetilde{V}^2\simeq0.23$ on the blue wing, whereas the differential phase reaches $-9.2^\circ$ on the red wing. For clarity, we show the average over the four longest baselines. All subsequent analyses use the six baselines individually.

\section{\texorpdfstring{\oiii}{[O III]} gas kinematics}
\label{sec:sec3}

The visibility amplitude and differential phase across \oiii\ $\lambda5007$ reach their extrema on opposite sides of the systemic wavelength (Figure~\ref{fig:gpdata}c): the squared visibility drops to its minimum at $2.1503~\mu\mathrm{m}$ on the blue wing, whereas the differential phase reaches its minimum at $2.1547~\mu\mathrm{m}$ on the red wing, straddling systemic \oiii\ $\lambda5007$ ($2.1524~\mu\mathrm{m}$). Both spatial extent and photocenter displacement enter the interferometric observables. The displacement contribution is easiest to isolate in the limit of unresolved line and continuum sources, with $V_c\simeq e^{i\phi_c}$ and $V_\ell\simeq e^{i\phi_\ell}$. Equation~\ref{eq:Vtot_multiline} then gives
\begin{equation}
\Delta\phi_{\ell c}(\lambda)\equiv \phi_{\ell}(\lambda)-\phi_c
\simeq -2\pi\,\boldsymbol{u}(\lambda)\cdot\Big(\overline{\boldsymbol{x}}_{\ell}(\lambda)-\overline{\boldsymbol{x}}_c\Big),
\end{equation}
\noindent
and
\begin{equation}
\widetilde{V}^{2}(\lambda)=\frac{\big|V_{\rm tot}(\lambda)\big|^{2}}{\big|V_c(\lambda)\big|^{2}}
=\frac{1+f(\lambda)^2+2f(\lambda)\cos\!\big[\Delta\phi_{\ell c}(\lambda)\big]}{\big[1+f(\lambda)\big]^2},
\end{equation}
\noindent
with $f(\lambda)\equiv F_\ell(\lambda)/F_c(\lambda)$. In this limit, coincident photocenters yield zero differential phase and unit visibility, whereas spatially extended emission can lower the visibility even if its photocenter coincides with the continuum. Consequently, the most extended emission need not produce the largest phase excursion, suggesting that the visibility amplitudes and differential phases can trace distinct kinematic components. Below, we examine these two regimes separately using non-parametric inversions of the visibility amplitudes (Section~\ref{sec:outflow_nlr}) and differential phases (Section~\ref{sec:misaligh}), before modeling the full complex visibility jointly in Section~\ref{sec:sec4}.

\subsection{Asymmetric, outflowing gas on $\sim10$~pc scales}
\label{sec:outflow_nlr}

\begin{figure}
\centering
\includegraphics[width=0.47\textwidth]{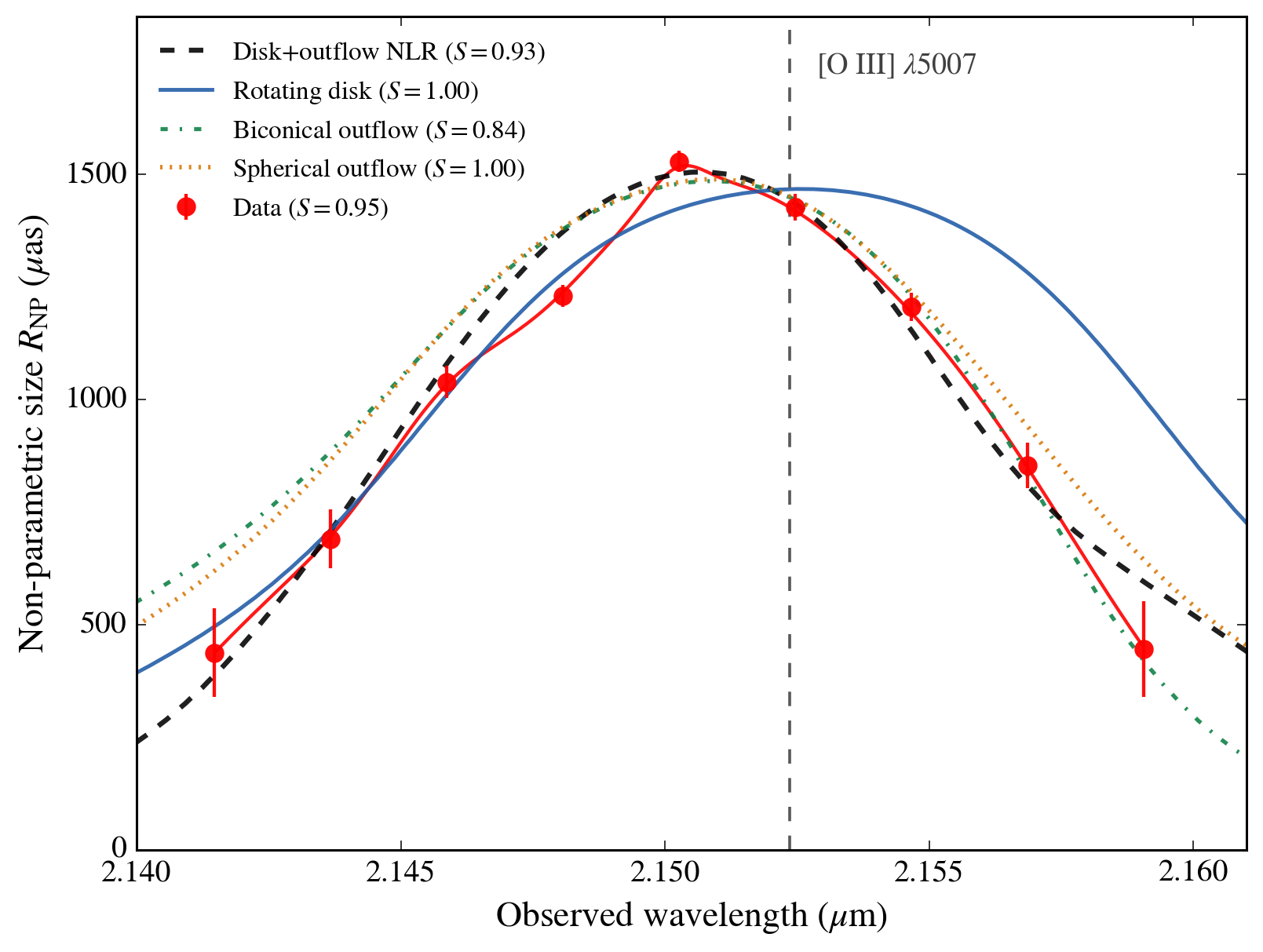}
\caption{Non-parametric size profile $R_{\rm NP}(\lambda)$ across \oiii\ $\lambda5007$ in J0351$-$1219. Red circles with error bars show the measurements in individual channels, and the solid red curve shows the fit. The vertical dashed line marks the systemic wavelength. For \oiii\ $\lambda5007$ alone, the combined disk and outflow model (black dashed, Section~\ref{sec:sec4}) gives $S=0.93$ (Equation~\ref{eq:symmetry_S}). The rotating disk (blue solid), biconical outflow (green dash-dotted), and spherical outflow (orange dotted) in Appendix~\ref{app:fullfit} yield $S=1.00$, 0.84, and 1.00, respectively. The rotating disk alone produces a profile centered near the systemic velocity ($+10\,\mathrm{km\,s^{-1}}$) and overpredicts the extent of the red wing.}
\label{fig:oiii_np_size}
\end{figure}

To quantify the angular extent of the \oiii\ emission in each velocity channel, we denote the differential visibility amplitude by $\widetilde{V}_b(\lambda)=\sqrt{\widetilde{V}_b^2(\lambda)}$ on baseline $b$. In the marginally resolved limit,
\begin{equation}
\begin{aligned}
1-\widetilde{V}_{b}(\lambda)
&\simeq
2\pi^2 [ u_b^2(\lambda)\,\Delta\sigma_{\alpha\alpha}(\lambda)
+2u_b(\lambda)v_b(\lambda)\,\Delta\sigma_{\alpha\delta}(\lambda) \\
&+v_b^2(\lambda)\,\Delta\sigma_{\delta\delta}(\lambda) ],
\end{aligned}
\label{eq:np_size_dvis}
\end{equation}
\noindent
where $\Delta\sigma_{ij}$ denotes the channel-level second central moments relative to the continuum. Inverting all six baselines per channel via weighted least squares yields the scalar non-parametric size estimator
\begin{equation}
R_{\rm NP}(\lambda) \equiv \left[\Delta\sigma_{\alpha\alpha}(\lambda)+\Delta\sigma_{\delta\delta}(\lambda)\right]^{1/2}.
\label{eq:np_size_def}
\end{equation}

The size profile of \oiii\ $\lambda5007$ peaks on the blue wing at $\Delta v\simeq-293\,\mathrm{km\,s^{-1}}$, where $R_{\rm NP}=1.53$~mas (11.7~pc), and declines steeply toward the red wing (Figure~\ref{fig:oiii_np_size}).

To quantify the symmetry of the size profile independently of its velocity shift, we compare the two wings about the centroid of the profile. We fit $R_{\rm NP}(\lambda)$ over 2.140--2.160~$\mu$m with a sum of five Gaussians and evaluate the fit on an 1800-point grid spanning 2.100--2.195~$\mu$m. The first moment, computed within five mean absolute deviations of the weighted median, lies at $-263\,\mathrm{km\,s^{-1}}$ relative to systemic. Denoting the size profile by $f(v)$, with $v=0$ at this centroid, we define
\begin{equation}
f_{+}(v)=\frac{f(v)+f(-v)}{2},\qquad
f_{-}(v)=\frac{f(v)-f(-v)}{2},
\end{equation}
\begin{equation}
S \equiv \frac{\int |f_{+}(v)|\,dv}{\int |f_{+}(v)|\,dv+\int |f_{-}(v)|\,dv},
\label{eq:symmetry_S}
\end{equation}
\noindent
where $S=1$ for a symmetric profile. We find $S_{\rm data}=0.954$. Thus, the size profile is nearly symmetric about its own centroid despite its appreciable blueshift. The blueward displacement favors an extended approaching flow. Since the trace in Equation~\ref{eq:np_size_def} is invariant under rotation, the size profile alone cannot constrain the position angle (PA) of the flow.

\subsection{Rotation on $\sim3$~pc scales}
\label{sec:misaligh}

\begin{figure*}
\centering
\includegraphics[width=\textwidth]{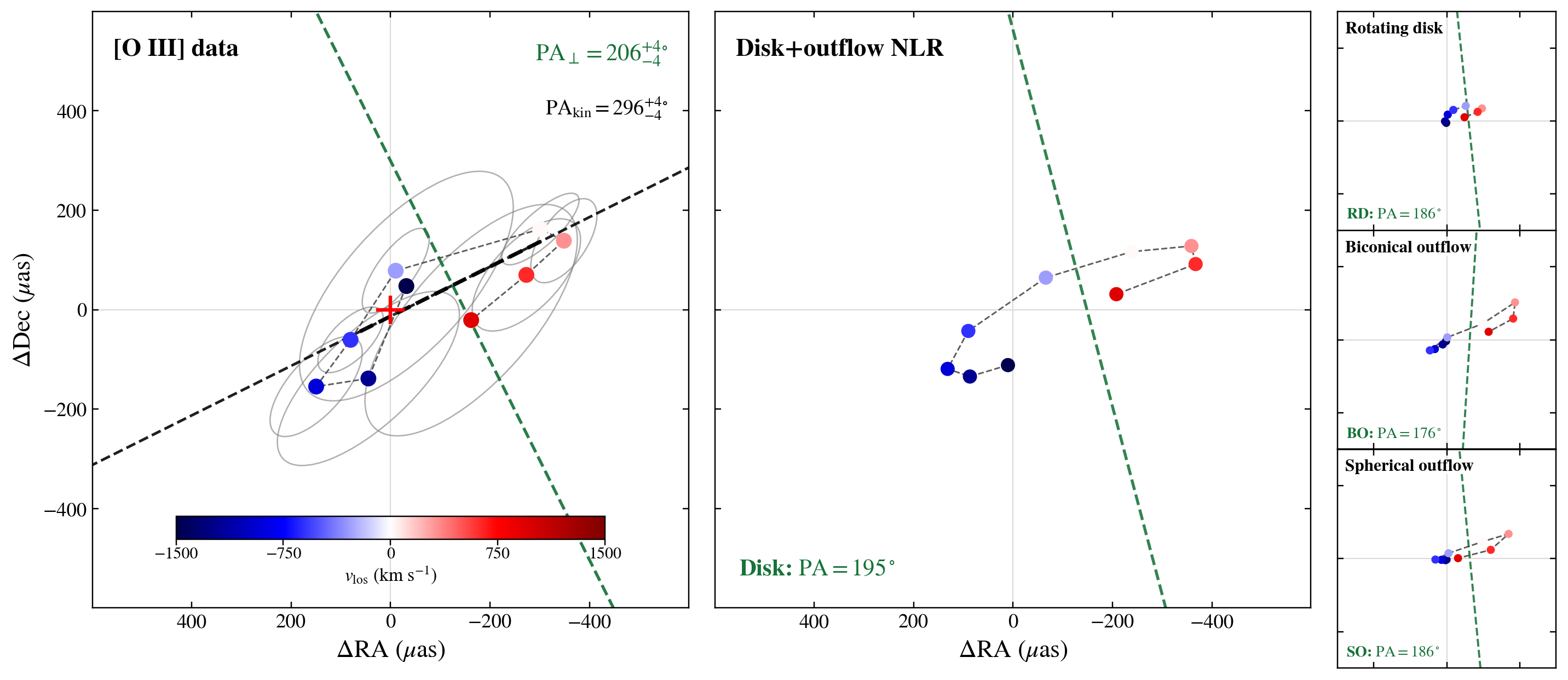}
\caption{Velocity-resolved spectro-astrometric photocenters of \oiii\ $\lambda5007$ in J0351$-$1219. \textit{Left:} six-baseline data inversion (Equation~\ref{eq:pc_phase_relation}), colored by line-of-sight velocity relative to systemic redshift (blue approaching, red receding). The red cross marks the unresolved continuum phase center, and gray ellipses denote joint 68\% positional confidence regions retaining the full RA--Dec covariance. The black dashed line traces the fitted blue-to-red kinematic gradient (${\rm PA}_{\rm kin}=296\pm4^\circ$), and the perpendicular green dashed line indicates the implied symmetry axis for pure rotation (${\rm PA}_\perp=206\pm4^\circ$). \textit{Middle:} identical photocenter extraction applied to the adopted Disk+outflow NLR model (Section~\ref{sec:sec4}), with the green dashed guide marking the rotating-disk symmetry axis (${\rm PA}_{\rm disk}=195^\circ$) through the model midpoint. \textit{Right:} stacked column of the three single-component NLR benchmarks from Appendix~\ref{app:fullfit} (top to bottom: rotating disk, biconical outflow, and spherical outflow), plotted on the exact same spatial scale ($\pm600~\mu$as) as the left and middle panels, with green dashed lines indicating each model's symmetry-axis PA through its midpoint. Broad-\hb\ photocenters are presented in Figure~\ref{fig:photocenter_hb}.}
\label{fig:photocenter}
\end{figure*}

We next recover the velocity-dependent photocenters of \oiii\ and broad \hb\ from the differential phases. In the marginally resolved, small-phase regime, the differential phase on baseline $b$ obeys
\begin{equation}
\Delta\phi_b(\lambda)\simeq -2\pi f_{\rm line}(\lambda)\left[u_b(\lambda)\Delta\alpha(\lambda)+v_b(\lambda)\Delta\delta(\lambda)\right],
\label{eq:pc_phase_relation}
\end{equation}
\noindent
where $f_{\rm line}=F_{\rm line}/F_{\rm tot}$ is the line-to-total flux fraction and $(\Delta\alpha,\Delta\delta)$ are the channel photocenter offsets relative to the continuum. Inverting all six baselines per channel $k$ via weighted least squares gives
\begin{equation}
\boldsymbol{p}_k=(A_k^{\mathsf T}W_kA_k)^{-1}A_k^{\mathsf T}W_k\boldsymbol{y}_k,
\label{eq:pc_wls}
\end{equation}
\noindent
with $\boldsymbol{p}_k=(\Delta\alpha_k,\Delta\delta_k)$, $A_{k,b}=[u_{k,b},v_{k,b}]$, and $y_{k,b}=-\Delta\phi_{k,b}/(2\pi f_{{\rm line},k})$, preserving the full $2\times2$ RA--Dec covariance $C_k=(A_k^{\mathsf T}W_kA_k)^{-1}$. On account of the lower per-channel differential-phase S/N across broad \hb\ relative to \oiii, we bin broad \hb\ in groups of four adjacent channels across 2.070--2.105~$\mu$m while leaving \oiii\ unbinned across 2.140--2.160~$\mu$m.

To isolate the projected kinematic orientation independently of any constant line--continuum shift, we fit
\begin{equation}
\boldsymbol{p}_k=\boldsymbol{p}_0+s_k\boldsymbol{d},\qquad
s_k=\operatorname{sgn}(v_{{\rm los},k}),
\label{eq:pc_redblue_fit}
\end{equation}
\noindent
via the Gaussian likelihood with covariances $C_k$, where $\boldsymbol{p}_0$ is a free midpoint and $\boldsymbol{\Delta p}=2\boldsymbol{d}$ is the blue-to-red separation vector. We measure its PA east of north,
\begin{equation}
{\rm PA}_{\rm kin}=\operatorname{atan2}(\Delta p_{\alpha},\Delta p_{\delta})\pmod{360^\circ},
\label{eq:pc_pa_kin}
\end{equation}
\noindent
and estimate the PA uncertainties from $2\times10^5$ covariance-weighted Gaussian draws. The red and blue photocenters are separated by $416~\mu$as (3.2~pc) in \oiii\ and $56~\mu$as (0.43~pc) in broad \hb. Relative to a velocity-independent photocenter, the improvement in fit is $2\ln\Lambda=\chi^2_0-\chi^2_1=98.2$ ($9.7\sigma$) for \oiii\ and 21.2 ($4.2\sigma$) for \hb.

The two gradients also differ in orientation. For \oiii, the blue-to-red direction is $\mathrm{PA}_{\rm kin}=296\pm4^\circ$ (Figure~\ref{fig:photocenter}). Comparing the two axes modulo $180^\circ$ gives $116\pm4^\circ$ for \oiii\ and $82^{+19}_{-31}\,{}^\circ$ for broad \hb\ (see Section~\ref{sec:sec5} and Figure~\ref{fig:photocenter_hb} for the NLR-subtracted broad-\hb\ photocenters). The nominal difference of $34^\circ$ motivates allowing the two emitting regions to have different orientations. The large uncertainty in the \hb\ PA, however, limits the significance of this difference.

The precision-weighted mean \oiii\ photocenter lies at $(\Delta\alpha,\Delta\delta)=(-102,+36)~\mu$as, or $108~\mu$as (0.82~pc) west-northwest of the continuum. The corresponding displacement of broad \hb\ is only $45~\mu$as (0.35~pc). The mean offset measures the asymmetry of the line emission about the continuum, whereas the red--blue separation measures the change in photocenter across the line.

The compact red--blue separation and the much larger extent of the blue wing are difficult to reconcile with a single kinematic component. A rotating disk alone fails to reproduce the blueshifted line profile and the visibility minimum ($\chi^2_\nu=3.52$). A biconical or spherical outflow improves the fit but places the outflow center 2.3 or 14.5~pc from the nucleus, respectively (Appendix~\ref{app:fullfit}, Table~\ref{tab:single_comp}, and Figures~\ref{fig:models} and \ref{fig:detail_disky}--\ref{fig:detail_sphere}). We therefore allow rotation and outflow to contribute to the same \oiii\ profile.

\section{Dynamical modeling}
\label{sec:sec4}

We model the spectrum, squared visibilities, and differential phases on all six baselines simultaneously. This allows us to test whether the same distribution of gas can account for the line profiles, the spatial extent of the emission, and the velocity-dependent photocenters (Figures~\ref{fig:gpspec} and \ref{fig:gpdata}). Appendix~\ref{sec:fitdata} describes how we calculate these observables.

\subsection{Construction of the three-component model}
\label{sec:models}

We assign broad \hb\ to the BLR and allow two components to contribute to both \oiii\ and narrow \hb. An extended biconical outflow accounts for the large spatial extent of the blue wing. Attenuation of the receding cone and azimuthal variations in emissivity allow the two sides of the flow to differ in brightness \citep{Antonucci1993ARAA,UrryPadovani1995PASP,RamosAlmeida2017NatAs}. We introduce a compact rotating disk to account for the ordered displacement of the \oiii\ photocenter across the line (Section~\ref{sec:misaligh}).

The relation between the observed velocity gradient and the symmetry axis of the emitting gas depends on the velocity field. In a rotating disk, the gradient follows the projected major axis, placing the disk axis at $\mathrm{PA}_\perp=206\pm4^\circ$ for the observed \oiii\ gradient. Radial motion in the BLR can instead produce a gradient along its projected symmetry axis. Given this ambiguity and the nominal $34^\circ$ difference between the two gradients (Section~\ref{sec:misaligh}), we fit $\mathrm{PA}_{\rm disk}$ and $\mathrm{PA}_{\rm BLR}$ independently.

The scalar size profile $R_{\rm NP}(\lambda)$ supplies no independent PA for the extended wind (Section~\ref{sec:outflow_nlr}). We assume that the wind emerges along the BLR axis and therefore set $\mathrm{PA}_{\rm out}=\mathrm{PA}_{\rm BLR}$. The BLR and outflow share the BH position $(Y_0,Z_0)$. We allow the disk light center $(Y_{0,\rm disk},Z_{0,\rm disk})$ to vary to account for the west-northwest displacement of the \oiii\ emission. We examine its origin in Section~\ref{sec:disk_nature}.

We adopt a common inclination $\theta_i$ and BH mass $M_{\rm BH}$ for all three components. Each consists of $1.5\times10^5$ emitting clouds with coordinates $(x,y,z,v_x,v_y,v_z)$, where $x$ lies along the line of sight (LOS) and $(y,z)$ span the sky plane.

The circular velocity of the BLR and disk gas depends on the BH mass and the extended mass enclosed beyond a transition radius $r_0$. We adopt the continuous rotation curve
\begin{equation}
v_{\rm circ}^2(r)=\frac{GM_{\rm BH}}{r}
\begin{cases}
1, & r<r_0,\\
1+A\left(q^\eta-q_0^\eta\right), & r\geq r_0,
\end{cases}
\label{eq:shared_rotation_curve}
\end{equation}
\noindent
where $q=r/(1~{\rm pc})$, $q_0=r_0/(1~{\rm pc})$, $A>0$ normalizes the extended enclosed mass, and $\eta$ sets its radial slope. The relative balance between BH and extended mass is inferred directly from the joint fit.

\subsubsection{Broad-line region}
\label{sec:model_thickdisk}

Following \citet{Pancoast2014MNRAS}, we model the broad \hb\ emission as a thick, potentially anisotropic disk. Cloud radii follow a shifted Gamma distribution specified by a mean radius $\mu$ (in light-days), shape parameter $\beta=1.5$ (fixed), and inner-edge fraction $F$ (supplemented by a relativistic inner cutoff at the Schwarzschild radius). Polar angles are drawn within a half-opening angle $\theta_{\rm o}$, with vertical concentration toward the disk faces controlled by $\gamma_{\rm BLR}$.

Cloud velocities are evaluated in the shared gravitational potential (Equation~\ref{eq:shared_rotation_curve}) as a Bernoulli mixture of circular orbits and outward radial streaming at speed $v_{\rm circ}(r)$, governed by the streaming fraction $f_{\rm flow}$. Emissivity weights incorporate an anisotropy parameter $\kappa_{\rm BLR}$, while a midplane transparency parameter $\xi_{\rm BLR}$ ($0$ for an opaque midplane, $1$ for full transparency) regulates the fraction of clouds mirrored across the equatorial plane, introducing near--far side asymmetry.

\subsubsection{Rotating disk}
\label{sec:model_disk}

To describe the compact, rotating narrow-line gas (\oiii\ and narrow \hb) outside the BLR, we adopt a flared rotating disk moving in the shared gravitational potential (Equation~\ref{eq:shared_rotation_curve}). Its face-on radial surface brightness follows a \sersic\ profile,
\begin{equation}
I(R) = I_0 \exp\!\left[-\left(\frac{R}{R_{\rm e}}\right)^{1/n}\right],
\label{equ:sersic}
\end{equation}
\noindent
truncated to $R_{\rm in}\le R\le R_{\rm out}$ (with $R_{\rm out}=1$~kpc fixed beyond the $\sim0.75$~kpc GRAVITY fiber field of view). Clouds are sampled in cylindrical radius $R$ according to $q(R)\propto R\,I(R)$ with uniform azimuth, and vertically from a Gaussian profile of flared scale height $H(R)=a(R)\,R$, where the aspect ratio $a(R)$ interpolates linearly in $\log R$ from $a_{\rm in}=0.05$ to a free outer value $a_{\rm out}$ reached at $4R_{\rm e}$. Circular rotation follows Equation~\ref{eq:shared_rotation_curve}, supplemented by an isotropic 1D turbulent velocity dispersion $V_{\rm turb}$ and midplane transparency $\xi_{\rm disk}$. Since the light center is free, we fix the disk's azimuthal emissivity perturbation to $a_1=0$.

\subsubsection{Asymmetric biconical outflow}
\label{sec:model_bicone}

To capture the extended, blueshifted narrow-line emission on tens-to-hundreds of parsec scales, we adopt a hollow biconical outflow with a deprojected \sersic\ radial emissivity profile (Equation~\ref{equ:sersic}) truncated to $R_{\rm in}\le r\le R_{\rm out}$ ($R_{\rm out}=1$~kpc fixed). Cloud directions are drawn uniformly between polar half-opening angles $\theta_{\min}$ and $\theta_{\max}$ around the shared symmetry axis and mirrored to form the receding counter-cone, whose emission is dimmed by the attenuation factor $\xi_{\rm out}$.

Assuming launch from $R_{\rm in}$ with conservation of specific angular momentum, the rotational velocity declines as
\begin{equation}
V_{\rm rot}(r)=V_{K,\rm in} \left(\frac{r}{R_{\rm in}}\right)^{-1},
\label{equ:vrot}
\end{equation}
\noindent
where $V_{K,\rm in} \equiv \sqrt{GM_\mathrm{BH}/R_\mathrm{in}}$, while the intrinsic radial speed follows a power law,
\begin{equation}
v_r(r)=v_{\rm in}\left(\frac{r}{R_{\rm in}}\right)^{-\gamma},
\label{equ:vin}
\end{equation}
\noindent
with launch speed $v_{\rm in}>0$ and radial index $\gamma$. On top of this ordered velocity field, we add an independent isotropic random velocity drawn from a Gaussian of one-dimensional dispersion $V_{\rm turb}$ to represent unresolved turbulence within the wind. Because extended nuclear winds commonly display azimuthal brightness structure on account of clumpy illumination or interactions with the host interstellar medium, we include a first-order azimuthal emissivity perturbation,
\begin{equation}
w(\phi)\propto 1+a_1\cos(\phi-\phi_1),
\label{eq:outflow_fourier}
\end{equation}
\noindent
where $\phi$ is the intrinsic azimuth about the outflow axis and $(a_1,\phi_1)$ set the perturbation amplitude and phase.

\subsection{Results}
\label{sec:pfit}
\label{sec:composite_nlr}
\label{sec:physmodel}
\label{sec:nlr_geometry}
\label{sec:nlr_disk}

We fit 40 free parameters to 884 measurements over 2.03--2.18~$\mu$m. These comprise 68 spectral channels and, for each of the six baselines, 68 squared visibilities and 68 differential phases. We convolve the model spectra and complex visibilities with the GRAVITY line-spread function ($R\simeq500$, $\sigma_{\rm inst}=230\,\mathrm{km\,s^{-1}}$). We fit the \oiii\ $\lambda5007$ and narrow \hb\ fluxes independently for the disk and the outflow, fixing the \oiii\ $\lambda4959/\lambda5007$ ratio to its atomic value in both components.

We multiply the formal spectral uncertainties by 0.25 to bring the reduced $\chi^2$ of the continuum close to unity. During the fit, we also multiply the phase uncertainties by 0.7 to give greater weight to the astrometric signal. We use the original phase uncertainties when reporting $\chi^2$ for all models.

We sample the joint posterior using dynamic nested sampling ({\tt dynesty}; \citealt{Speagle2020MNRAS}). The initial run uses 1000 live points and stops at $\Delta\ln Z=0.02$. We add 500 live points per subsequent batch, up to a maximum of 30 batches. Table~\ref{tab:physical_model} lists the importance-weighted posterior means and marginal $1\sigma$ uncertainties. Figures~\ref{fig:corner_blr}--\ref{fig:corner_outflow} show the joint posterior distributions from this sampling run, divided into three parameter subsets for readability. We propagate the correlated posterior to the radial profiles in Figures~\ref{fig:vcir} and \ref{fig:outflowrate} using importance-weighted posterior draws. For the simpler single-component benchmarks in Appendix~\ref{app:fullfit}, we perform multi-start global optimization with the Covariance Matrix Adaptation Evolution Strategy (CMA-ES; \citealt{ES1978,Hansen2016arXiv}) via {\tt evosax} (180 independent starts, 1000 generations, population size 200; Table~\ref{tab:single_comp}).

\begin{table*}[t]
\caption{Parameters and posterior means of the adopted three-component model.}
\label{tab:physical_model}\label{tab:nlr_results}
\centering
\footnotesize
\setlength{\tabcolsep}{4pt}
\renewcommand{\arraystretch}{1.12}
\resizebox{\textwidth}{!}{%
\begin{tabular}{llll}
\hline\hline
Parameter & Unit & Physical meaning & Posterior mean ($\pm 1\sigma$) \\
\hline
\multicolumn{4}{c}{\textit{Shared nuclear geometry and gravitational potential}}\\
\hline
$Y_0$ & pc & Sky-plane east--west offset of the SMBH/BLR/outflow center relative to continuum & $-0.02 \pm 0.05$ \\
$Z_0$ & pc & Sky-plane north--south offset of the SMBH/BLR/outflow center relative to continuum & $+0.15 \pm 0.05$ \\
$\theta_i$ & deg & Common line-of-sight inclination across all three components & $32.9 \pm 2.9$ \\
$\mathrm{PA}_{\rm BLR}$ & deg & Common position angle of the BLR and outflow symmetry axis ($\mathrm{PA}_{\rm out}=\mathrm{PA}_{\rm BLR}$) & $261.2 \pm 3.7$ \\
$\log(M_{\rm BH}/M_\odot)$ & dex & Central supermassive black hole mass & $8.27 \pm 0.12$ \\
$\log A$ & dex & Normalization of the extended enclosed-mass term beyond $r_0$ & $-1.07 \pm 0.89$ \\
$r_0$ & pc & Transition radius for the extended enclosed-mass contribution & $0.48 \pm 0.25$ \\
$\eta$ & \ldots & Radial power-law exponent of the extended enclosed-mass term & $0.20 \pm 0.11$ \\
\hline
\multicolumn{4}{c}{\textit{Broad-line region (broad \hb)}}\\
\hline
$\log(\mu/{\rm ld})$ & dex & Mean BLR radius of the shifted-Gamma radial distribution & $1.89 \pm 0.12$ \\
$F$ & \ldots & Inner-edge fraction $R_{\rm in}/\mu$ (shape parameter $\beta=1.5$ fixed) & $0.003^{+0.004}_{-0.003}$ \\
$\theta_{\rm o}$ & deg & Half-opening angle of the thick BLR disk & $51.2 \pm 4.2$ \\
$\kappa_{\rm BLR}$ & \ldots & Emission anisotropy parameter (near- vs.\ far-side illumination) & $+0.12 \pm 0.13$ \\
$\gamma_{\rm BLR}$ & \ldots & Vertical concentration of BLR clouds toward the disk surface & $2.40 \pm 0.45$ \\
$\xi_{\rm BLR}$ & \ldots & Midplane transparency (0 = opaque, 1 = transparent) & $0.75 \pm 0.18$ \\
$f_{\rm flow}$ & \ldots & Fraction of BLR clouds on outward radial streaming trajectories & $0.63 \pm 0.22$ \\
\hline
\multicolumn{4}{c}{\textit{Rotating disk (inner narrow-line gas)}}\\
\hline
$Y_{0,\rm disk},\,Z_{0,\rm disk}$ & pc & Sky-plane east--west and north--south offsets of the disk light center & $-3.81 \pm 0.31,\;+0.72 \pm 0.27$ \\
$\mathrm{PA}_{\rm disk}$ & deg & Position angle of the disk symmetry axis & $194.8 \pm 9.6$ \\
$\log(R_{\rm in}/{\rm pc})$ & dex & Inner truncation radius & $-1.27 \pm 0.51$ \\
$\log(R_{\rm e}/{\rm pc})$ & dex & Cylindrical \sersic\ effective radius & $1.02 \pm 0.12$ \\
$n$ & \ldots & \sersic\ radial profile index & $1.74 \pm 0.48$ \\
$a_{\rm out}$ & \ldots & Outer vertical aspect ratio $H/R$ & $0.35 \pm 0.20$ \\
$V_{\rm turb}$ & km\,s$^{-1}$ & Isotropic 1D turbulent velocity dispersion & $218 \pm 54$ \\
$\xi_{\rm disk}$ & \ldots & Midplane transparency (0 = opaque, 1 = transparent) & $0.50 \pm 0.26$ \\
\hline
\multicolumn{4}{c}{\textit{Asymmetric biconical outflow (extended narrow-line gas)}}\\
\hline
$\log(R_{\rm in}/{\rm pc})$ & dex & Inner launch radius & $+0.13 \pm 0.27$ \\
$\log(R_{\rm e}/{\rm pc})$ & dex & Deprojected \sersic\ effective radius & $1.83 \pm 0.10$ \\
$n$ & \ldots & \sersic\ radial profile index & $6.71 \pm 0.92$ \\
$\theta_{\min},\,\theta_{\max}$ & deg & Inner and outer half-opening angles of the hollow bicone & $46.5 \pm 1.3,\;57.5 \pm 4.6$ \\
$v_{\rm in}$ & km\,s$^{-1}$ & Radial outflow velocity at $R_{\rm in}$ & $3853 \pm 795$ \\
$\gamma$ & \ldots & Radial velocity scaling index ($v_r \propto r^{-\gamma}$) & $0.32 \pm 0.04$ \\
$V_{\rm turb}$ & km\,s$^{-1}$ & Isotropic 1D turbulent velocity dispersion & $211 \pm 16$ \\
$\xi_{\rm out}$ & \ldots & Relative attenuation factor of the receding far cone & $0.088 \pm 0.013$ \\
$a_1,\,\phi_1$ & \ldots,\,deg & Amplitude and phase of $m=1$ azimuthal emissivity asymmetry & $0.94 \pm 0.05,\;254.7 \pm 5.0$ \\
\hline
\multicolumn{4}{c}{\textit{Line flux normalizations and fit statistics (DF error weight restored to 1.0)}}\\
\hline
$\log F_{\rm H\beta,BLR}$ & \ldots & Broad \hb\ integrated flux normalization & $-1.373 \pm 0.004$ \\
$\log F_{\rm [O\,III],disk},\,\log F_{\rm H\beta,disk}$ & \ldots & Rotating disk \oiii\ $\lambda5007$ and narrow \hb\ flux normalizations & $-2.22 \pm 0.03,\;-2.83 \pm 0.07$ \\
$\log F_{\rm [O\,III],out},\,\log F_{\rm H\beta,out}$ & \ldots & Outflow \oiii\ $\lambda5007$ and narrow \hb\ flux normalizations & $-1.94 \pm 0.02,\;-2.85 \pm 0.04$ \\
$\chi^2/\mathrm{dof}$ ($\chi^2_\nu$) & \ldots & Global goodness of fit ($\chi^2_{r,S}=1.91$, $\chi^2_{r,\widetilde{V}^2}=1.15$, $\chi^2_{r,\phi}=0.98$) & $1001.3 / 844$ ($1.19$) \\
\hline
\end{tabular}}
\tablefoot{Importance-weighted posterior means and $1\sigma$ marginal standard deviations from dynamic nested sampling with {\tt dynesty} (joint posterior distributions split across Appendix Figures~\ref{fig:corner_blr}--\ref{fig:corner_outflow}) for the adopted three-component model (Section~\ref{sec:models}), in which the BLR and biconical outflow share a common SMBH center $(Y_0,Z_0)$ and symmetry axis ($\mathrm{PA}_{\rm out}=\mathrm{PA}_{\rm BLR}$), the rotating disk has an independent sky-plane center $(Y_{0,\rm disk},Z_{0,\rm disk})$ and orientation $\mathrm{PA}_{\rm disk}$, and all three components share $\theta_i$ and the continuous gravitational potential (Equation~\ref{eq:shared_rotation_curve}). The \oiii\ $\lambda4959/\lambda5007$ flux ratio is fixed to its atomic value for both narrow-line components. Goodness-of-fit values are evaluated on the unified 884-point data set after restoring the differential-phase error weight to unity (Section~\ref{sec:pfit}); the differential-phase $\chi^2$ across the \oiii\ (2.115--2.175~$\mu$m) and \hb\ (2.05--2.115~$\mu$m) windows are $\chi^2_{\phi,{\rm [O\,III]}}=163.6$ and $\chi^2_{\phi,{\rm H\beta}}=183.8$, respectively.}
\end{table*}

\begin{table}[t]
\caption{Characteristic emission radii of the BLR and narrow-line components in the adopted three-component model.}
\label{tab:nlr_rmean}
\centering
\small
\setlength{\tabcolsep}{6pt}
\renewcommand{\arraystretch}{1.2}
\begin{tabular}{lcc}
\hline\hline
Component & $R_{\rm mean,3D}$ (pc) & $R_{\rm mean,proj}$ (pc) \\
\hline
BLR (\hb) & $0.065$ & $0.054$ \\
Rotating disk (\oiii) & $7.1$ & $4.8$ \\
Biconical outflow (\oiii) & $167$ & $147$ \\
Total narrow-line (\oiii) & $112$ & $98$ \\
\hline
\end{tabular}
\tablefoot{Flux-weighted mean 3D radii ($R_{\rm mean,3D}$) and projected sky-plane radii relative to each component's center ($R_{\rm mean,proj}$) for the adopted three-component model (Table~\ref{tab:physical_model}). The total \oiii\ row combines the rotating disk ($\simeq34.3\%$ of \oiii\ $\lambda5007$ flux) and biconical outflow ($\simeq65.7\%$).}
\end{table}

The three-component model gives the lowest reduced $\chi^2$ of the geometries considered ($\chi^2_\nu=1.19$, Table~\ref{tab:single_comp}). It reproduces the blueward displacement of the \oiii\ size profile (Figure~\ref{fig:oiii_np_size}), the west-northwest photocenter offset, and the change in photocenter across the line (Figure~\ref{fig:photocenter}). Figure~\ref{fig:detail_physical} compares the model with the data on each baseline.

Allowing the disk and BLR orientations to vary independently (Section~\ref{sec:models}) yields two distinct projected axes. The disk symmetry axis lies at $\mathrm{PA}_{\rm disk}=194.8\pm9.6^\circ$, while the common BLR and outflow axis lies at $\mathrm{PA}_{\rm BLR}=261.2\pm3.7^\circ$. The resulting $\sim66^\circ$ separation refers to the fitted symmetry axes. The observed $34^\circ$ difference refers to the velocity gradients, whose relation to the symmetry axes depends on the balance between rotation and radial motion.

\begin{figure*}[!t]
\centering
\includegraphics[width=\textwidth]{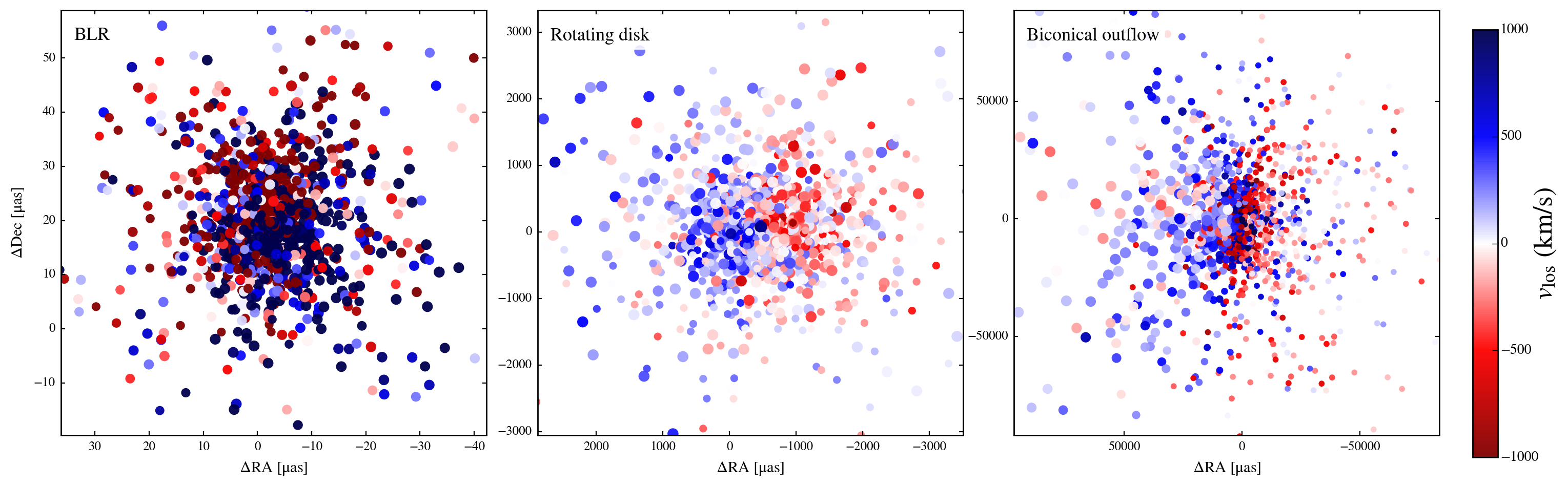}\par
\includegraphics[width=\textwidth]{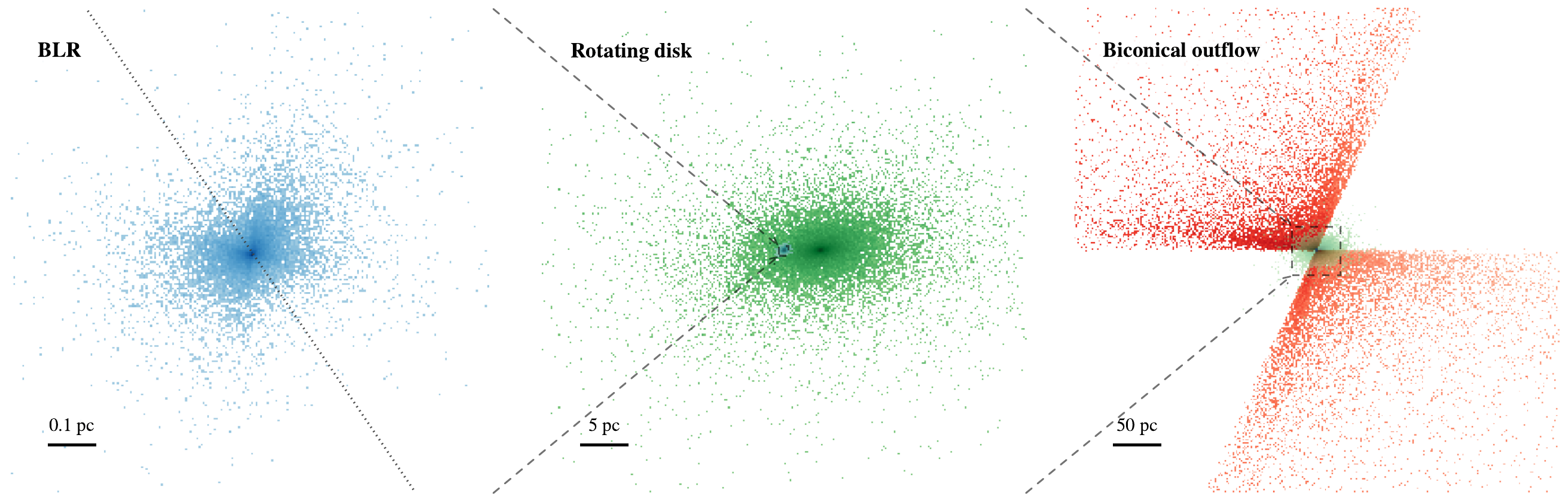}
\includegraphics[width=\textwidth]{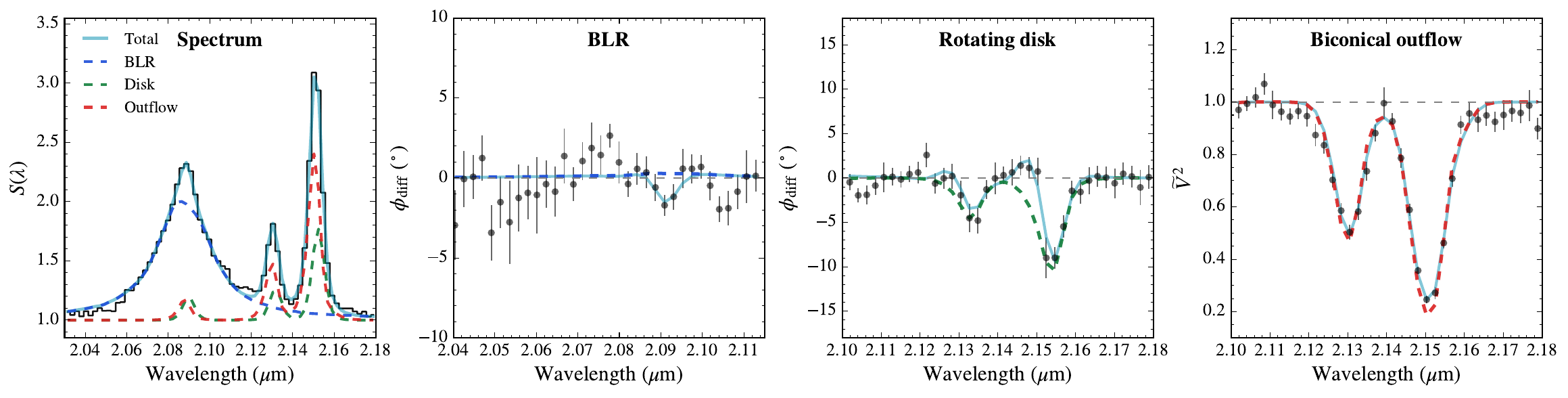}
\caption{Multi-scale cloud geometry and spectral/interferometric decomposition of the adopted three-component model (Section~\ref{sec:composite_nlr}), comprising the BLR (blue), rotating disk (green), and asymmetric biconical outflow (red). \textit{Top:} Sky projections of the BLR, rotating disk, and biconical outflow (left to right). Symbol size reflects the cloud emissivity. The color scale gives the LOS velocity, positive toward the observer (blue), and saturates at $\pm1000\,\mathrm{km\,s^{-1}}$. \textit{Middle (edge-on view):} Emissivity-weighted cloud histograms in the observer-frame $(y,x)$ plane, with sky-plane coordinate $y$ horizontal and line-of-sight coordinate $x$ vertical, centered on the BLR centroid on logarithmic color scales. Scale bars denote 0.1, 5, and 50~pc (fields of view of 1, 50, and 500~pc); outer panels overlay inner components, dashed boxes and arrows mark nested views, and the dotted guide in the left panel indicates the minor principal axis of the plotted BLR distribution. \textit{Bottom:} continuum-normalized spectrum $S(\lambda)$, differential phases across broad \hb\ and \oiii, and continuum-normalized squared visibilities across \oiii\ (left to right). Black steps denote the spectrum and black points with unweighted formal error bars show the four-longest-baseline averages. Cyan solid curves trace the total model; colored dashed curves isolate individual components evaluated with the same continuum via Equation~\ref{eq:Vtot_multiline}.}
\label{fig:geometry}
\end{figure*}

The three components contribute differently to the spectrum and the interferometric observables (Table~\ref{tab:nlr_rmean} and Figure~\ref{fig:geometry}).
\begin{enumerate}
\item The \textit{BLR} has a mean radius of 0.065~pc and a half-opening angle of $51.2\pm4.2^\circ$. The fit favors modest midplane attenuation ($\xi_{\rm BLR}=0.75\pm0.18$) and a substantial outward-streaming fraction ($f_{\rm flow}=0.63\pm0.22$). We examine the implications for the \hb\ velocity gradient and BH mass in Section~\ref{sec:sec5}.
\item The \textit{rotating disk} contributes only $34.3\%$ of the \oiii\ $\lambda5007$ flux but dominates the differential phase across both lines of the doublet. The disk is moderately flared ($a_{\rm out}=0.35\pm0.20$), with a \sersic\ effective radius $R_{\rm e}=10.5\pm2.8$~pc and index $n=1.74\pm0.48$. Its projected major axis lies at $284.8^\circ$, close to the observed \oiii\ gradient. The disk light centroid lies 3.81~pc west-northwest of the BH (Figure~\ref{fig:torus_sb}).
\item The \textit{biconical outflow} supplies the remaining $65.7\%$ of the \oiii\ flux and produces the deep visibility minimum. Its emission extends well beyond the disk ($R_{\rm e}=67.7\pm15.8$~pc, $n=6.71\pm0.92$). Strong attenuation of the receding cone ($\xi_{\rm out}=0.088\pm0.013$) and an azimuthal variation in emissivity ($a_1=0.94\pm0.05$) account for the blueshift and brightness asymmetry. The wind decelerates from $v_{\rm in}=3853\pm795\,\mathrm{km\,s^{-1}}$ at $R_{\rm in}=1.34^{+1.18}_{-0.63}$~pc, with $\gamma=0.32\pm0.04$.
\end{enumerate}

This division of the \oiii\ flux explains why the phase and visibility minima occur at different velocities (Figure~\ref{fig:gpdata}c). The extended wind contributes strongly to the total flux on the blue wing, but much of this emission is spatially resolved. The more compact disk retains sufficient coherent flux to dominate the phase signal on the red wing. Rotation and outflow also coexist in the NLRs of nearby Seyfert galaxies \citep{StorchiBergmann2010MNRAS,Freitas2018MNRAS}.

The joint posterior also reveals a distinct excitation contrast between the two narrow-line components (Figure~\ref{fig:geometry}, bottom left). The narrow-line flux ratio is $\mathrm{[O\,III]}\,\lambda5007/\mathrm{H\beta}=4.1\pm0.7$ ($\log=0.61\pm0.07$) in the rotating disk versus $8.1\pm0.7$ ($\log=0.91\pm0.04$) in the biconical outflow---a factor of $2.0\pm0.4$ higher in the wind ($99.8\%$ posterior probability). Both ratios lie within the AGN photoionization regime, and without diagnostic transitions such as [N\,{\sc ii}], [S\,{\sc ii}], or [O\,{\sc i}] (outside our $K$-band coverage) we cannot test directly for shock excitation. However, the factor-of-two suppression of \oiii/\hb\ in the compact disk ($R_{\rm mean,3D}=7.1$~pc) relative to the extended wind ($167$~pc) is naturally expected if gas in the denser inner disk approaches or exceeds the critical density for collisional de-excitation of \oiii\ $\lambda5007$ ($n_{\rm crit}\simeq7\times10^5\,\mathrm{cm^{-3}}$; \citealt{Osterbrock2006}), or experiences stronger equatorial shielding of the ionizing continuum.

The mean radius of the rotating disk places it near the expected scale of the dusty circumnuclear structure at the luminosity of J0351$-$1219 \citep{gra24cao,RamosAlmeida2017NatAs}. Before examining the nature of this gas (Section~\ref{sec:disk_nature}), we consider how the geometry inferred from the narrow lines affects the BH mass derived from broad \hb.

\FloatBarrier

\section{The dynamical black hole mass}
\label{sec:sec5}

\begin{figure}[!t]
\centering
\includegraphics[width=\columnwidth]{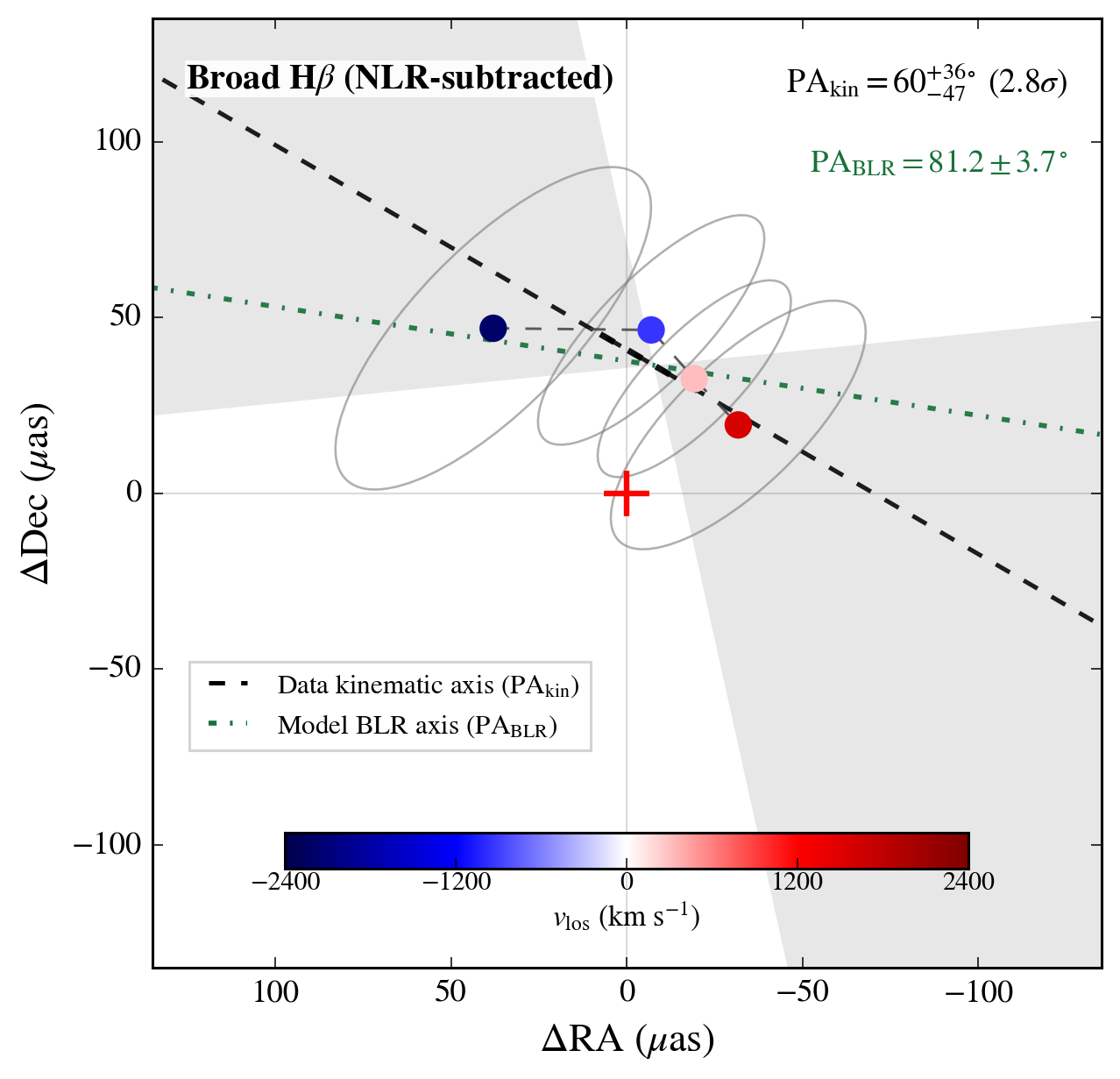}
\caption{Velocity-resolved spectro-astrometric photocenters of broad \hb\ in J0351$-$1219 after subtracting the narrow-\hb\ contribution of the adopted rotating disk and biconical outflow in complex visibility space, binned in groups of four adjacent channels across 2.070--2.105~$\mu$m. Colored points and gray ellipses denote the six-baseline data inversion (Equation~\ref{eq:pc_phase_relation}) and joint 68\% RA--Dec confidence regions around the continuum phase center (red cross). The black dashed line and gray shaded wedge mark the kinematic axis (${\rm PA}_{\rm kin}=60^{+36}_{-47}\,{}^\circ\bmod180^\circ$, $2.8\sigma$, separation $35~\mu$as $\simeq0.27$~pc) and its 68\% angular uncertainty. The green dash-dotted line shows the adopted BLR symmetry axis (${\rm PA}_{\rm BLR}=81.2\pm3.7^\circ\bmod180^\circ$; Table~\ref{tab:physical_model}).}
\label{fig:photocenter_hb}
\end{figure}

Our forward modeling in Section~\ref{sec:sec4} fits the BLR and both narrow-line components simultaneously and self-consistently in complex visibility space. To inspect the broad-\hb\ spectro-astrometric signal directly in a non-parametric way, we take advantage of the fact that the adopted three-component model accurately reproduces the \oiii\ and narrow-\hb\ spectrum and per-baseline observables (Table~\ref{tab:physical_model} and Appendix Figure~\ref{fig:detail_physical}). Subtracting the modeled narrow-\hb\ spectrum and complex visibility of the rotating disk and biconical outflow via $S_{\rm BLR+c}=S_{\rm obs}-f_{\rm NLR}$ and $V_{\rm BLR+c}=(S_{\rm obs}V_{\rm tot,obs}-f_{\rm NLR}V_{\rm NLR})/S_{\rm BLR+c}$ (Equation~\ref{eq:Vtot_multiline}) isolates the broad-\hb\ emission. Re-inverting the four-channel binned photocenters across 2.070--2.105~$\mu$m removes the westward bias of the near-systemic red channel (shifting the east--west midpoint from $-22$ to $-8~\mu$as) and reduces the red--blue separation from $56~\mu$as ($0.43$~pc, $4.2\sigma$) to $35~\mu$as ($0.27$~pc, $2.8\sigma$), leaving a monotonic progression along $\mathrm{PA}_{\rm kin}=60^{+36}_{-47}\,{}^\circ\bmod180^\circ$ (Figure~\ref{fig:photocenter_hb}).

Both the asymmetric broad-\hb\ line profile and this velocity-resolved photocenter progression point to a BLR with a substantial outward radial-streaming component ($f_{\rm flow}=0.63\pm0.22$; Table~\ref{tab:physical_model}) rather than pure circular rotation. In a radially streaming BLR, the projected velocity gradient aligns with the symmetry axis rather than the perpendicular major axis (Section~\ref{sec:model_thickdisk}), naturally accounting for the orientation offset noted in Section~\ref{sec:misaligh}: modulo $180^\circ$, the fitted BLR symmetry axis ($\mathrm{PA}_{\rm BLR}=81.2\pm3.7^\circ$) agrees within $1\sigma$ with both the NLR-subtracted ($60^{+36}_{-47}\,{}^\circ$) and unsubtracted ($82^{+19}_{-31}\,{}^\circ$) broad-\hb\ gradients (Figure~\ref{fig:photocenter_hb}), whereas in the rotating disk the \oiii\ gradient follows the projected major axis. Similar radial-streaming BLR geometries have been inferred in nearby AGNs \citep{Williams2020ApJ,GravityCollaboration2020}.

At $2.8\sigma$ significance in the NLR-subtracted phases, however, broad \hb\ alone cannot securely determine the BLR inclination. Its characteristic size $\mu$ is constrained largely through the broad-\hb\ line profile and the unresolved squared visibility ($\widetilde{V}^2=0.994\pm0.010$ across the broad wings, which excludes $\mu\gtrsim1000$~light-days) rather than by a high-signal-to-noise differential-phase S-curve alone. Because the photocenters trace the luminosity-weighted cloud distribution, this leaves strong degeneracies among the BLR radius, opening angle, inclination, radial streaming, and emission anisotropy \citep{Pancoast2014MNRAS,GravityCollaboration2020}, directly visible in the tight $\log M_{\rm BH}$--$\log\mu$ covariance in Appendix Figure~\ref{fig:corner_blr}. Indeed, fitting the NLR-subtracted broad-\hb\ spectrum, differential phases, and visibilities alone---without narrow-line constraints---produces a shallow likelihood surface that mildly favors a larger, more face-on BLR ($\theta_i\simeq11$--$14^\circ$, $\mu\simeq200$--$450$~light-days, $\log\,(M_{\rm BH}/M_\odot)\simeq9.0$--$9.6$). Likewise, the single-component narrow-line benchmarks in Appendix~\ref{app:fullfit} yield higher masses ($\log\,(M_{\rm BH}/M_\odot)=9.01$ and $9.44$ for the biconical and spherical outflows, respectively; Table~\ref{tab:single_comp}) because they are governed by the large-scale ($\sim70$--$80$~pc) \oiii\ emission and miss the compact ($r\simeq7.1$~pc) rotating inner disk.

We therefore link the BLR inclination and central potential to the narrow-line components in the full three-component fit (Section~\ref{sec:models}), which alone provides a tight constraint on the common inclination ($\theta_i=32.9\pm2.9^\circ$) while enforcing the small-scale dynamical ceiling of the inner \oiii\ disk ($v_{\rm circ}\sin\theta_i\simeq187\,\mathrm{km\,s^{-1}}$, implying $M_{\rm BH}\sin^2\theta_i\lesssim5.8\times10^7\,M_\odot$ via Equation~\ref{eq:shared_rotation_curve}). Conditional on this jointly constrained geometry, we obtain
\begin{equation}
\begin{aligned}
\log\,(M_{\rm BH}/M_\odot)&=8.27\pm0.12,\\
M_{\rm BH}&\simeq1.86^{+0.59}_{-0.45}\times10^8\,M_\odot,
\end{aligned}
\label{eq:mbh_composite}
\end{equation}
\noindent
for a mean BLR radius of $\mu\simeq78$~light-days. Combined with the bolometric luminosity inferred from the spectral energy distribution (SED), $\log\,(L_{\rm bol}/\mathrm{erg\,s^{-1}})=47.62$ \citep{j0351sed}, this mass implies $L_{\rm bol}/L_{\rm Edd}\simeq17.8$ (13.5--23.5 for the $1\sigma$ mass uncertainty). Because $M_{\rm BH}\propto\sin^{-2}\theta_i$, the formal uncertainty in Equation~\ref{eq:mbh_composite} remains conditional on the shared-inclination assumption; higher-signal-to-noise \hb\ differential phases will be required to constrain the BLR inclination, size, and BH mass independently of the narrow lines.

At the optical luminosity measured with ERIS (Section~\ref{sec:sec2}), the local \hb\ radius--luminosity ($R$--$L$) relation of \citet{Bentz2013ApJ} predicts a radius of 838~light-days. Our inferred radius of $\mu\simeq78$~light-days falls $1.03\pm0.12$~dex below this prediction. Reverberation mapping of rapidly accreting AGNs \citep{Du2019ApJ} and GRAVITY interferometry \citep{gra24san} similarly find compact BLRs in high-Eddington systems. Self-shadowing by a geometrically thick inner disk or a softer ionizing continuum could reduce the ionizing flux incident on the BLR at a given optical luminosity, though the inferred offset also inherits the inclination and size degeneracies discussed above.

\section{Discussion}
\label{sec:sec6}

\subsection{Nature of the rotating disk}
\label{sec:disk_nature}

\begin{figure*}[t]
\centering
\includegraphics[width=\textwidth]{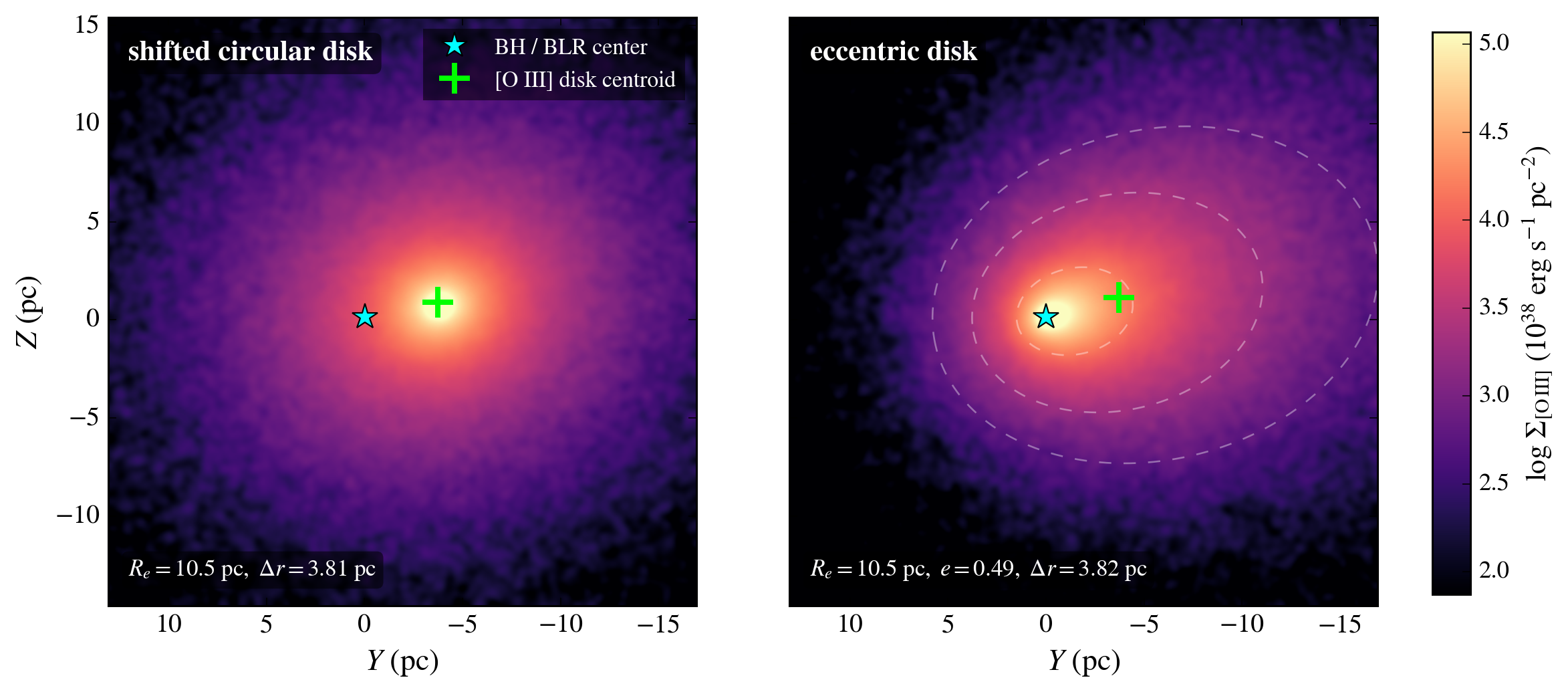}
\caption{Projected \oiii\ surface-brightness comparison for the rotating disk in J0351$-$1219 on a common logarithmic color scale. \textit{Left:} adopted model (shifted circular disk; Table~\ref{tab:physical_model}) with $R_{\rm e}=10.5$~pc, $n=1.74$, $a_{\rm out}=0.35$, and ${\rm PA}_{\rm disk}=194.8^\circ$, whose full-disk \oiii\ flux-weighted centroid (lime cross) is displaced by $\Delta r=3.81$~pc ($0.50$~mas) west-northwest from the BH/BLR center (cyan star). \textit{Right:} illustrative steady-state eccentric ($m=1$) Keplerian cloud disk anchored directly on the BH focus with identical $R_{\rm e}=10.5$~pc, $n=1.74$, inclination, and PA. Dashed white curves trace representative Keplerian orbits at semi-major axes $a=3.0$, $7.5$, and $11.5$~pc. An eccentricity of $e=0.49$ reproduces the full $\Delta r=3.81$~pc west-northwest offset via Keplerian apocenter pile-up while preserving zero net velocity shift ($\langle v_{\rm los}\rangle\simeq0$).}
\label{fig:torus_sb}
\end{figure*}

At the heart of our three-component model lies an effective decomposition of a continuous circumnuclear flow into dynamical zones according to which kinematics dominate the observables, rather than three physically isolated structures. In a unified disk--wind picture, an equatorial inflow supplies the BLR and launches a centrifugal or radiatively driven wind on roughly the BLR-to-torus scale \citep[e.g.,][]{Blandford1982MNRAS,Hoenig2019ApJ}. Within the wind launching and acceleration zone, the radial outflow speed remains smaller than the orbital velocity ($v_{\rm out}<v_{\rm rot}$), so the spatially resolved \oiii\ kinematics appear dominated by rotation. Beyond this inner zone, conservation of specific angular momentum causes the rotational speed to decline rapidly with equatorial radius as $v_{\rm rot}\propto r_{\rm eq}^{-1}$ (Equation~\ref{equ:vrot}), whereas $v_{\rm out}$ decouples from rotation and evolves according to the local driving and drag physics; at larger radii, the observations therefore become outflow-dominated. The hierarchical spatial scales recovered by our joint fit---a compact BLR ($\sim0.065$~pc), a rotating inner \oiii\ zone (mean radius 7.1~pc), and an extended biconical wind (launching at 1.3~pc and extending to $\gtrsim100$~pc)---follow this dynamical sequence qualitatively, while the lower narrow \oiii/\hb\ ratio in the rotating component ($4.1\pm0.7$) than in the outflow ($8.1\pm0.7$; Section~\ref{sec:composite_nlr}) is likewise consistent with denser gas near the base of the wind expanding to lower densities at larger radii.

In this interpretation, parameterizing the rotating \oiii\ component as a moderately flared, geometrically thin disk ($a_{\rm out}=0.35\pm0.15$) does not imply that the entire circumnuclear gas reservoir is geometrically thin. Just as optical thickness depends on the transition being probed, the apparent geometry of \oiii\ $\lambda5007$ reflects the specific physical conditions---direct exposure to the ionizing continuum and electron densities near or below the critical density $n_{\rm crit}\simeq7\times10^5\,\mathrm{cm^{-3}}$---under which this forbidden line radiates efficiently. Cospatial gas observed in infrared dust continuum, molecular lines, or lower-ionization tracers may present a substantially thicker vertical distribution. At the flux-weighted mean radius of the rotating \oiii\ zone (7.1~pc), the inferred circular speed is $\simeq344\,\mathrm{km\,s^{-1}}$, confirming that orbital motion can broaden the narrow lines appreciably on dusty-torus scales. In Centaurus~A, \citet{Nakatani2026} resolved an Fe~K$\alpha$ component with $\mathrm{FWHM}=1900\pm400\,\mathrm{km\,s^{-1}}$ in the \textit{XRISM}/Resolve spectrum, intermediate in width between the main torus and the X-ray BLR. They associate this component with the inner torus at $\sim0.13$~pc. Their adopted inclination of $50^\circ$ gives a rotation speed of $\mathrm{FWHM}/(2\sin i)\simeq1240\,\mathrm{km\,s^{-1}}$, more than three times that inferred at 7.1~pc for the \oiii\ disk in J0351$-$1219.

The \oiii\ disk is also markedly asymmetric. The 0.82~pc west-northwest offset from the continuum in Section~\ref{sec:misaligh} refers to the mean photocenter across the line, which includes emission from both the disk and the wind. Isolating the disk in the joint fit places its light centroid 3.81~pc from the BH at $\mathrm{PA}=281.5^\circ$ (Figure~\ref{fig:torus_sb}). The compact optical continuum and the proximity of the broad \hb\ photocenter to it favor an asymmetry in the disk emission over a shift of the continuum reference.

The direction of the offset provides a useful clue. It lies nearly along the projected major axis of the disk ($284.8^\circ$), where preferentially illuminating one side of a circular disk would also favor one sign of the projected velocity. To test this possibility, we center the disk on the BH and weight its emission by $w(\phi)\propto1+a_1\cos(\phi-\phi_1)$ with $a_1=1$. Aligning the maximum toward the west-northwest shifts the centroid by only 2.53~pc, shifts the mean LOS velocity by $\sim199\,\mathrm{km\,s^{-1}}$, and degrades the total $\chi^2$ by $\Delta\chi^2=+394$; even at the optimal azimuth, the centroid offset reaches only 1.99~pc with $\Delta\chi^2=+140$.

An eccentric disk offers a way to displace the light centroid while preserving the mean velocity. Clouds spend more time near apocenter, where they move most slowly, and the time-averaged velocity over a closed orbit vanishes. In the illustrative model in Figure~\ref{fig:torus_sb}, we place the clouds on nested Keplerian ellipses with the BH at their common focus and apocenters to the west-northwest. Keeping the same \sersic\ parameters, inclination, and PA, we reproduce the fitted offset with an eccentricity of $e=0.49$. This geometry also accounts for the large westward excursions of the photocenter near systemic velocity (Figure~\ref{fig:photocenter}). In simulations of gas-rich nuclei, eccentric $m=1$ modes on 1--30~pc scales can exert gravitational torques that drive gas inward \citep{Hopkins2010MNRAS}. Such a disk could help sustain the high accretion rate inferred for J0351$-$1219.

Illumination and extinction may further modify the brightness distribution. In NGC~4151, for example, clumpy absorbers filter the ionizing continuum incident on the NLR \citep{Kraemer2008ApJ}. In J0351$-$1219, the projected wind axis lies within $\sim20^\circ$ of the disk offset. Illumination along the cone, interaction with the wind, or shadowing by a warped torus could therefore enhance the contrast between the two sides of the disk. Alternatively, a displaced BH could carry the accretion disk and BLR with it. Distinguishing these possibilities requires an independent reference for the host galaxy center from stellar or molecular gas astrometry.

\subsection{Dynamical mass in the inner 10 pc}
\label{sec:mdyn}

\begin{figure*}[!t]
\centering
\includegraphics[width=\textwidth]{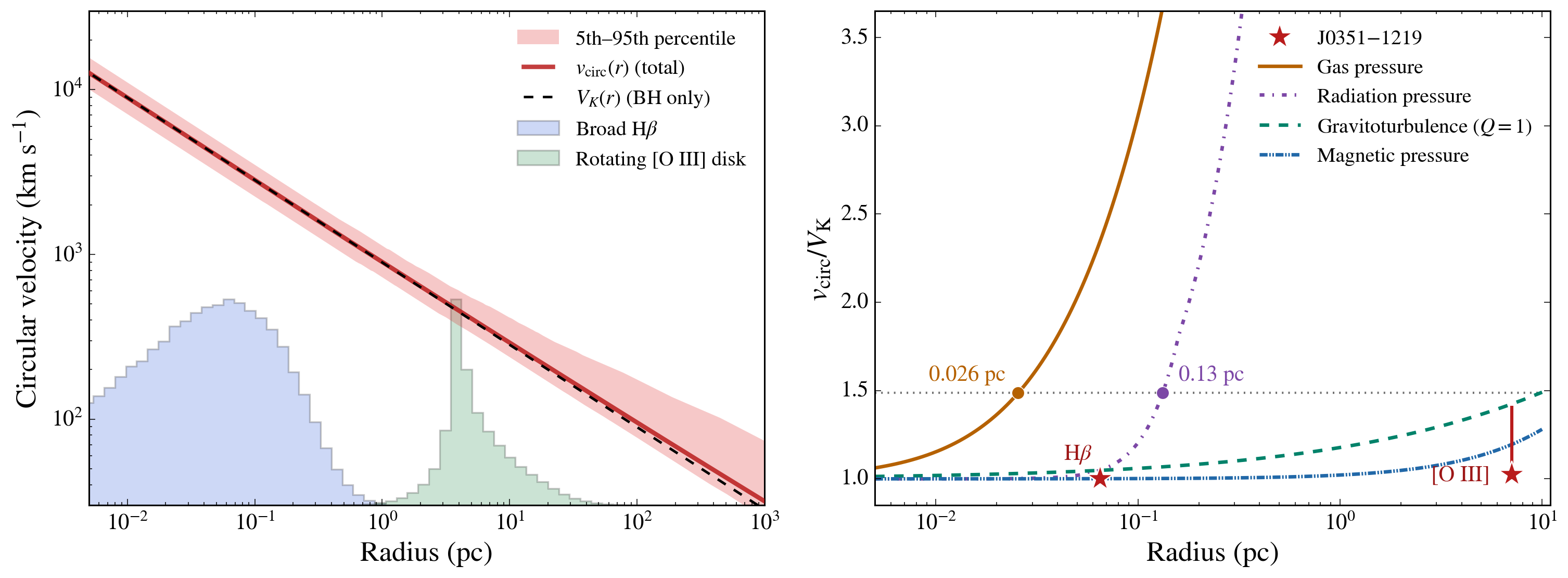}
\caption{Circular velocity in J0351$-$1219. \textit{Left:} The joint fit to \hb\ and \oiii\ (red) and the Keplerian velocity $V_{\rm K}=(GM_{\rm BH}/r)^{1/2}$ for the BH alone (black dashed). The shaded band encloses the 5th--95th percentiles of 300 importance-weighted draws from the joint {\tt dynesty} posterior (Table~\ref{tab:physical_model}). The histograms show $dL/d\ln r$ for broad \hb\ and the rotating component of \oiii, each normalized to its peak. \textit{Right:} Red stars give the fitted $v_{\rm circ}/V_{\rm K}$ at the mean radii of the BLR and rotating disk (Table~\ref{tab:nlr_rmean}). The vertical bar spans the 5th--95th percentiles at fixed radius. The BLR ratio is unity by construction. Curves show four accretion disk models from \citet{Hopkins2026OJAp} scaled to J0351$-$1219. The dotted line marks the 95th-percentile upper limit on $v_{\rm circ}/V_{\rm K}$ at 10~pc. The circles mark the radii at which the gas- and radiation-pressure models exhaust the 95th-percentile non-BH mass within 10~pc.}
\label{fig:vcir}
\end{figure*}

By resolving the velocity gradients of both broad \hb\ and \oiii\ in J0351$-$1219, we can trace a rotation curve over more than two decades in radius and test the enclosed mass profile of a quasar at $z=3.3$ (Figure~\ref{fig:vcir}). The BLR and the rotating \oiii\ disk have flux-weighted mean radii of 0.065 and 7.1~pc, respectively (Table~\ref{tab:nlr_rmean}). Broad \hb\ sets the central mass scale, against which we measure departures from Keplerian rotation in \oiii. The inner rotation curve depends on our assumption that the radially streaming BLR clouds move at the local circular speed (Section~\ref{sec:model_thickdisk}).

Beyond $r_0=0.48\pm0.25$~pc, the posterior-mean extended mass term adds only a modest contribution ($\log A=-1.07\pm0.89$, $\eta=0.20\pm0.11$; Equation~\ref{eq:shared_rotation_curve}), leaving the inner 10~pc nearly Keplerian. At the mean radius of the rotating \oiii\ disk (7.1~pc), $v_{\rm circ}/V_{\rm K}=1.03$ (5th--95th percentiles, 1.00--1.41). At 10~pc the posterior-mean circular velocity is $291\,\mathrm{km\,s^{-1}}$ (5th--95th percentiles, $238$--$415\,\mathrm{km\,s^{-1}}$), close to the BH-only value of $283\,\mathrm{km\,s^{-1}}$. Extrapolating the model gives $96\,\mathrm{km\,s^{-1}}$ at 100~pc and $32\,\mathrm{km\,s^{-1}}$ at 1~kpc.

The corresponding dynamical mass, $M_{\rm enc}(<r)=rv_{\rm circ}^2/G$, is $1.97\times10^8\,M_\odot$ within 10~pc (5th--95th percentiles, $[1.3\text{--}4.0]\times10^8\,M_\odot$). Subtracting the BH leaves only $\sim1.1\times10^7\,M_\odot$ ($0.06\,M_{\rm BH}$) for the posterior-mean profile, with a 95th-percentile upper limit of $2.0\times10^8\,M_\odot$ on the extended mass inside 10~pc (corresponding to $v_{\rm circ}/V_{\rm K}\le1.49$, or $\lesssim1.2\,M_{\rm BH}$ at fixed $M_{\rm BH}$). Any accretion disk extending out to 10~pc can therefore contribute at most $\sim1.2\,M_{\rm BH}$ at 95\% credibility.

A simple structural estimate shows that a host stellar bulge can readily fit within this budget. If J0351$-$1219 follows the local $M_{\rm BH}$--$M_{\rm bulge}$ scaling relation of \citet{Kormendy2013ARAA}, $M_{\rm BH}=1.86\times10^8\,M_\odot$ implies a total bulge stellar mass of $M_\star\simeq4.3\times10^{10}\,M_\odot$. Deprojecting spherical \sersic\ profiles with representative effective radii $R_{\rm e}=1$--$2$~kpc yields a stellar mass enclosed within 10~pc of $(0.3\text{--}2.0)\times10^5\,M_\odot$ ($<10^{-3}\,M_{\rm BH}$) for an exponential disk ($n=1$), $(0.9\text{--}4.2)\times10^6\,M_\odot$ ($0.005\text{--}0.02\,M_{\rm BH}$) for $n=2$, and $(2.0\text{--}6.5)\times10^7\,M_\odot$ ($0.11\text{--}0.35\,M_{\rm BH}$) for a de~Vaucouleurs spheroid ($n=4$); only an exceptionally compact cusp ($R_{\rm e}\lesssim0.5$~kpc, $n=4$) reaches $M_\star(<10~{\rm pc})\simeq2.0\times10^8\,M_\odot\approx M_{\rm BH}$. Typical host stellar profiles thus leave the inner 10~pc BH-dominated and consistent with our near-Keplerian measurement, unless the BH lies substantially below the local scaling relation or is embedded in an unusually dense nuclear star cluster.

In nearby AGNs, water masers constrain the mass of the subparsec disk in NGC~4258 to $\sim1\%$ of the BH mass or less \citep{Miyoshi1995Nature,Kuo2018ApJ}. Molecular gas observations of Circinus \citep{Izumi2023Science} and maser kinematics in NGC~1068 \citep{Gallimore2023ApJ} likewise favor nearly Keplerian rotation. Broad lines probe even smaller radii through reverberation mapping \citep{PetersonWandel1999ApJ} and interferometry \citep{GravityCollaboration2018_3C273,GravityCollaboration2021_NGC3783}. The weaker constraint on the disk mass in J0351$-$1219 applies at much larger radii, where accretion disk models differ most strongly in their predicted rotation curves \citep{Hopkins2026OJAp}.

We compare the inferred rotation curve with the predictions of \citet[][their Figure~2 and Equations~11, 19, 22, and 29]{Hopkins2026OJAp}. For each model we compute $v_{\rm circ}/V_{\rm K}=[1+M_{\rm disk}(<r)/M_{\rm BH}]^{1/2}$, neglecting the stellar contribution. We adopt a stress parameter $\alpha=0.1$ and a steady accretion rate of $32.6\,M_\odot\,\mathrm{yr^{-1}}$ from the SED \citep{j0351sed}, corresponding to $\dot m\equiv0.1\dot M c^2/L_{\rm Edd}\simeq7.9$ in their convention. At 10~pc, a magnetically supported disk and a self-gravitating turbulent disk with Toomre $Q=1$ have masses of $\sim0.64$ and $\sim1.22$ times $M_{\rm BH}$, respectively. Both remain consistent with our 95th-percentile upper limit, with the magnetically supported branch leaving room for a nuclear stellar population.

The gas-pressure branch of a standard $\alpha$ disk \citep{Shakura1973AA} accumulates mass much more rapidly with radius. For a disk truncated within 10~pc, the outer radius $R_{\rm tr}$ must satisfy
\begin{equation}
M_{\rm disk}(<R_{\rm tr})\leq M_{\rm enc}(<10~{\rm pc})-M_{\rm BH}.
\end{equation}
\noindent
Even adopting the conservative 95th-percentile upper limit on the non-BH mass inside 10~pc ($1.2\,M_{\rm BH}$), extrapolating the gas-pressure solution to the accretion rate of J0351$-$1219 gives $R_{\rm tr}\lesssim0.026$~pc (falling to $0.003$~pc for the posterior-mean profile), well inside the BLR. Radiation pressure may dominate at such a high $\dot m$. Even the radiation-pressure solution reaches the same 95th-percentile mass limit at $\sim0.13$~pc ($0.06$~pc for the posterior-mean profile). These are generous upper bounds based on the 10~pc mass alone. A stellar contribution or a tighter constraint on the enclosed mass at smaller radii would reduce both estimates. Since Equation~\ref{eq:shared_rotation_curve} imposes Keplerian motion inside $r_0$, the data cannot locate the disk edge directly. Neither branch of the standard disk can extend uninterrupted to the scales traced by \oiii.

\subsection{The outflow rate}
\label{sec:outflowrate}

We now turn from the mass enclosed within the rotating disk to the rate at which the wind removes gas from the nucleus. The dynamical model gives the radial velocity and \oiii\ luminosity of the outflow as a function of radius. The velocity law in Equation~\ref{equ:vin} implies a decline from $\sim3850\,\mathrm{km\,s^{-1}}$ at $R_{\rm in}=1.34$~pc ($\sim3690\,\mathrm{km\,s^{-1}}$ in the innermost radial shell at 1.5~pc) to $\sim2020$ and $960\,\mathrm{km\,s^{-1}}$ at 10 and 100~pc, respectively. Converting the line luminosity to a mass flux requires an estimate of the gas density.

We convert the outflow \oiii\ luminosity into an ionized gas mass using the ionization-parameter and emissivity calibrations of \citet{Baron2019MNRAS} and \citet{Davies2020MNRAS}. Combining our fitted total narrow-line ratio \oiii/\hb\ $=6.04$ with a fiducial AGN value $\log\,([\mathrm{N\,II}]/\mathrm{H}\alpha)=-0.3$ (outside the GRAVITY $K$-band coverage) yields $\log U=-3.04$ and a reference electron density $n_e\simeq1.45\times10^6\,\mathrm{cm^{-3}}$ at $1$~kpc for $\log\,(L_{\rm bol}/\mathrm{erg\,s^{-1}})=47.62$. In the \citet{Baron2019MNRAS} calibration, $U$ denotes the volume-averaged ionization parameter of dusty NLR clouds inferred from optical line ratios, for which typical Seyfert and quasar NLRs span $\log U\simeq-3.2$ to $-2.4$ (whereas LINERs lie below $\log U\lesssim-3.5$, and values of $\log U\sim-1$ correspond instead to the illuminated face of radiation-pressure-confined clouds or coronal-line zones). Moreover, the total narrow-line ratio is lowered by the denser rotating disk ($4.1\pm0.7$; Section~\ref{sec:composite_nlr}); adopting the outflow-only ratio (\oiii/\hb\ $=8.1\pm0.7$) raises $\log U$ to $-2.84$ (a softer ionizing spectrum at high Eddington ratio may also modestly suppress \oiii/\hb\ at fixed $U$), lowers $n_e$ to $9.3\times10^5\,\mathrm{cm^{-3}}$, and increases $M_{\rm out}$ by $29\%$, well within our systematic density uncertainty. For a dusty gas of solar abundance ($\gamma_{\rm [O\,III]}=8.02\times10^{-25}\,\mathrm{erg\,cm^3\,s^{-1}}$), applying the outflow fraction measured with GRAVITY ($65.7\%$) to the ERIS \oiii\ $\lambda5007$ luminosity ($6.0\times10^{44}\,\mathrm{erg\,s^{-1}}$) gives a fiducial ionized outflow mass of $M_{\rm out}\simeq4.0\times10^5\,M_\odot$. We assess the effect of the aperture difference in Section~\ref{sec:feedback}.

\begin{figure*}
\centering
\includegraphics[width=\textwidth]{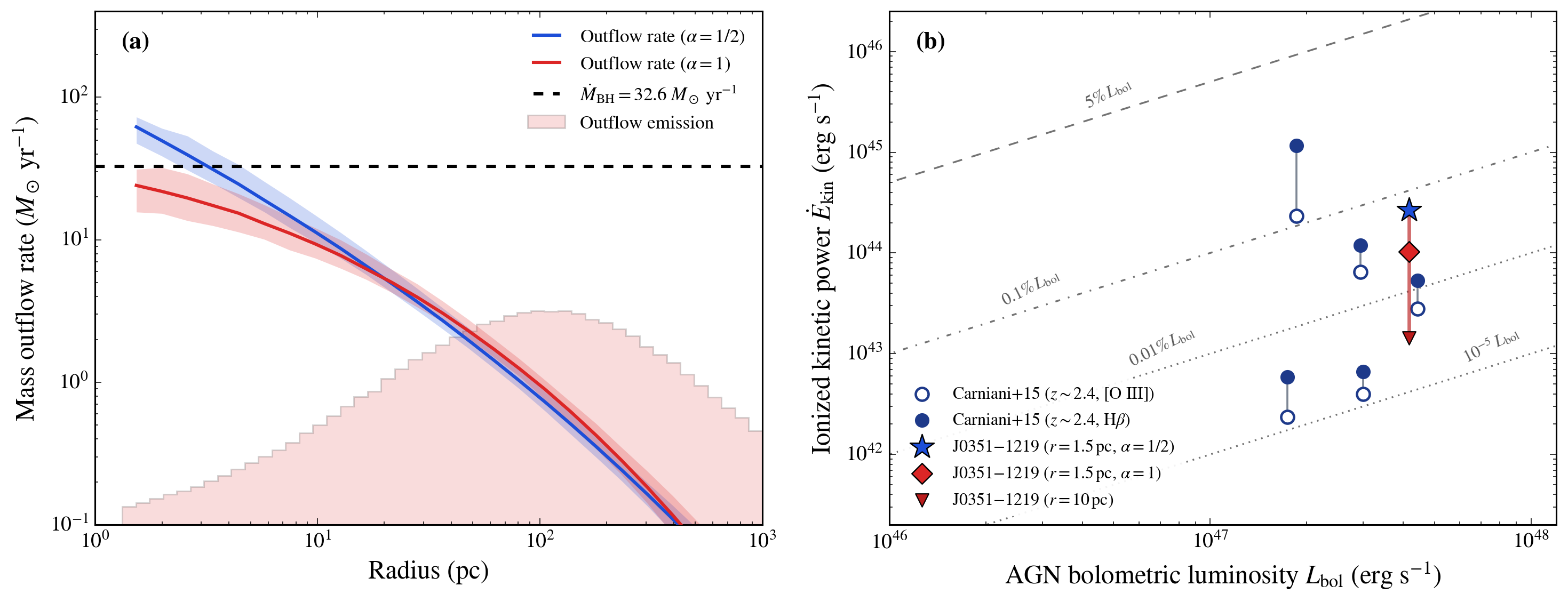}
\caption{Ionized mass outflow rate and kinetic power of the adopted three-component model. \textit{Panel (a):} radial mass-flow profiles $\dot{M}_{\rm out}(r)$ for shell-mass weights $M_k\propto L_k^{1/2}$ (blue) and $M_k\propto L_k$ (red), normalized to $M_{\rm out}\simeq4.0\times10^5\,M_\odot$ (Equation~\ref{eq:mdot_shell}). Shaded bands denote 2.5th--97.5th percentile ranges from 80 importance-weighted draws from the joint {\tt dynesty} posterior (Table~\ref{tab:physical_model}). The black dashed line marks the SED-based accretion rate, $\dot{M}_{\rm BH}=32.6\,M_\odot\,\mathrm{yr^{-1}}$, and the red histogram shows the peak-normalized emissivity-weighted outflow radial distribution ($dL/d\ln r$). \textit{Panel (b):} ionized kinetic power $\dot{E}_{\rm kin}$ versus AGN bolometric luminosity $L_{\rm bol}$. J0351$-$1219 is plotted at $r=1.5$~pc for $\alpha=1/2$ (blue star) and $\alpha=1$ (red diamond), linked down to $r=10$~pc (red inverted triangle). Open and filled blue circles connected by vertical segments represent the \oiii- and \hb-based measurements for the five resolved $z\sim2.4$ luminous quasars from \citet[Tables~1 and 2]{Carniani2015AA}. Diagonal lines mark kinetic coupling efficiencies $\dot{E}_{\rm kin}/L_{\rm bol}=5\%$, $0.1\%$, $0.01\%$, and $10^{-5}$.}
\label{fig:outflowrate}
\end{figure*}

Normalizing shell masses to $M_{\rm out}$ via $M_k\propto L_k^\alpha$, where $L_k$ is the modeled shell luminosity and $\alpha=1/2$ or $1$, yields the radial mass-transport profile
\begin{equation}
\dot{M}_k=\frac{M_k}{\Delta R_k}\langle v_r\rangle_k,
\label{eq:mdot_shell}
\end{equation}
\noindent
where $\Delta R_k$ is the shell width. For $\alpha=1$, the mass tracks the luminosity at fixed density. Choosing $\alpha=1/2$ assigns relatively more mass to faint shells. Figure~\ref{fig:outflowrate}a shows the profiles and their 95\% credible bands (Section~\ref{sec:pfit}). The prescriptions differ most near the inner edge of the wind. At 1.5~pc, $\alpha=1/2$ and 1 give $\dot M_{\rm out}=62.0$ and $24.1\,M_\odot\,\mathrm{yr^{-1}}$, respectively. The estimates converge to $9.2$--$11.1\,M_\odot\,\mathrm{yr^{-1}}$ at 10~pc and $0.79$--$0.97\,M_\odot\,\mathrm{yr^{-1}}$ at 100~pc.

The inferred decline in $\dot{M}_{\rm out}$ is sensitive to the assumed radial density profile. Our calibration yields a reference density of $n_e\simeq1.45\times10^6\,\mathrm{cm^{-3}}$ at 1~kpc, already within a factor of $\sim2$ of the critical density for collisional de-excitation of \oiii\ $\lambda5007$ ($n_{\rm crit}\simeq7\times10^5\,\mathrm{cm^{-3}}$; \citealt{Osterbrock2006}). Extrapolating inward at fixed $U$ immediately exceeds $n_{\rm crit}$, where collisional de-excitation, shielding, and extinction complicate the conversion from luminosity to mass \citep{Davies2020MNRAS}---consistent with the lower \oiii/\hb\ ratio measured in the compact rotating disk (Section~\ref{sec:composite_nlr}). In the regime where $M_k/L_k\propto n_e^{-1}$, a density that decreases outward assigns more mass per unit luminosity to the outer shells and flattens the inferred profile. If the flow conserves mass, the observed luminosity distribution can instead constrain the density gradient. Changes in ionization, exchange of gas between phases, and past quasar variability can also alter the ionized mass flux. The innermost rates depend additionally on the launch radius and inclination.

Broad \hb\ probes the mass flux much closer to the BH. Integrating the two broad Gaussians fitted to the ERIS spectrum gives $L_{\rm H\beta,BLR}=8.65\times10^{44}\,\mathrm{erg\,s^{-1}}$. We estimate the ionized mass from $M_{\rm ion}=1.4m_pL_{\rm H\beta,BLR}/(\gamma_{\rm H\beta}n_e)$ \citep[e.g.,][]{Baldwin2003BLR}. For $T_e=10^4$~K and $n_e=10^{11}\,\mathrm{cm^{-3}}$, the Case~B emissivity coefficient $\gamma_{\rm H\beta}=1.84\times10^{-25}\,\mathrm{erg\,cm^3\,s^{-1}}$ \citep{Storey1995} gives $M_{\rm ion}\simeq55\,M_\odot$. Assigning equal mass to each BLR cloud, we obtain $\langle v_r\rangle\simeq2220\,\mathrm{km\,s^{-1}}$ and $\dot M_{\rm BLR}\simeq0.44\,M_\odot\,\mathrm{yr^{-1}}$ at 0.065~pc (Equation~\ref{eq:mdot_shell}). This rate is $\sim55$ times lower than the linear \oiii\ estimate at 1.5~pc. At $n_e=10^{10}\,\mathrm{cm^{-3}}$, the inferred BLR rate rises to $\sim5.3\,M_\odot\,\mathrm{yr^{-1}}$. The density dependence and optical depth effects in BLR clouds make this comparison uncertain by at least an order of magnitude \citep{Baldwin2003BLR}.

\subsection{AGN feedback}
\label{sec:feedback}

Comparing the two outflow rates at 1.5~pc with the SED-based accretion rate of $32.6\,M_\odot\,\mathrm{yr^{-1}}$ gives a mass-loading factor $\mathcal{B}\equiv\dot{M}_{\rm out}/\dot{M}_{\rm BH}\simeq0.74$--1.90. Thus, under either prescription, the ionized wind alone removes gas at a rate comparable to or greater than the BH accretion rate. Comparable nuclear inflow and outflow rates have also been inferred in local Seyfert galaxies \citep{Davies2020MNRAS}.

We compute the bulk ionized kinetic power $\dot{E}_{\rm kin}=\tfrac{1}{2}\dot{M}_{\rm out}v_r^2$ and momentum flux $\dot{p}=\dot{M}_{\rm out}v_r$. At $r=1.5$~pc ($v_r\simeq3690\,\mathrm{km\,s^{-1}}$), our profiles give $\dot{E}_{\rm kin}\simeq2.7\times10^{44}\,\mathrm{erg\,s^{-1}}$ ($\alpha=1/2$) and $1.0\times10^{44}\,\mathrm{erg\,s^{-1}}$ ($\alpha=1$), falling to $(1.2\text{--}1.4)\times10^{43}\,\mathrm{erg\,s^{-1}}$ at $10$~pc. Relative to $L_{\rm bol}=10^{47.62}\,\mathrm{erg\,s^{-1}}$, the ionized kinetic coupling efficiency at $1.5$~pc reaches $\dot{E}_{\rm kin}/L_{\rm bol}\simeq(2.5\text{--}6.4)\times10^{-4}$ ($0.025$--$0.064\%$), with a momentum ratio $\dot{p}/(L_{\rm bol}/c)\simeq(0.40\text{--}1.0)\times10^{-1}$ at $1.5$~pc ($0.84$--$1.0\times10^{-2}$ at $10$~pc).

Figure~\ref{fig:outflowrate}b places J0351$-$1219 on the $\dot{E}_{\rm kin}$--$L_{\rm bol}$ plane alongside the five spatially resolved $z\sim2.4$ luminous quasars ($L_{\rm AGN}\simeq[1.7\text{--}4.4]\times10^{47}\,\mathrm{erg\,s^{-1}}$) of \citet{Carniani2015AA}. Using SINFONI spectro-astrometry on $0.4$--$1.9$~kpc scales ($n_e=500\,\mathrm{cm^{-3}}$), \citet{Carniani2015AA} derive \oiii-based mass outflow rates of $6$--$140\,M_\odot\,\mathrm{yr^{-1}}$ and kinetic powers $\dot{E}_{\rm kin,[O\,III]}\simeq2.4\times10^{42}$--$2.3\times10^{44}\,\mathrm{erg\,s^{-1}}$ (a factor of $\sim2$--$5$ higher from \hb), corresponding to $\dot{E}_{\rm kin}/L_{\rm bol}\lesssim0.1\%$---well below the $\sim5\%\,L_{\rm bol}$ threshold commonly invoked for energy-driven galaxy quenching. The kinetic power we infer at 1.5~pc lies near the upper end of their kiloparsec-scale estimates. The comparison depends on both the adopted densities and the spatial scales sampled. As \citet{Carniani2015AA} emphasize, the modest kinetic efficiency of warm ionized gas relative to molecular outflows plausibly reflects that \oiii\ traces only a minor fraction ($<10\%$) of the total multiphase wind mass rather than an absence of energetic feedback.

The resolved wind velocity also permits direct comparison with cosmological subgrid prescriptions. For $M_{\rm BH}\simeq1.9\times10^8\,M_\odot$ and $L_{\rm bol}/L_{\rm Edd}\simeq18$, the high-accretion wind prescription in SIMBA \citep{Dave2019MNRAS} adopts launch speeds of $\sim1.0\times10^3\,\mathrm{km\,s^{-1}}$, matching our decelerated speed at $100$~pc ($v_r\simeq960\,\mathrm{km\,s^{-1}}$) while our deprojected parsec-scale velocity reaches $\sim3.7$--$3.9\times10^3\,\mathrm{km\,s^{-1}}$. Conversely, SIMBA injects a total momentum flux of $20L_{\rm bol}/c$, far exceeding the $\sim10^{-2}$--$10^{-1}\,L_{\rm bol}/c$ carried by \oiii-emitting gas alone. While nearby IFU surveys such as \citet{Harrison2014MNRAS} infer higher kpc-scale kinetic efficiencies ($\sim0.5$--$10\%$), those values depend sensitively on assumed densities and aperture-averaged geometries, and IllustrisTNG/TNG50 simulations show how wind propagation through the host ISM redistributes mass and energy across phases and radii \citep{Weinberger2017MNRAS,Nelson2019MNRAS}.

On larger scales, the additional \oiii\ emission detected with ERIS is concentrated in the line core. For comparable nuclear continua, the equivalent widths of 44.5 and 72.0~\angs\ in GRAVITY and ERIS, respectively (Figure~\ref{fig:gpspec}), imply that $\sim38\%$ of the \oiii\ flux in ERIS arises outside the GRAVITY fiber. The narrower Gaussian accounts for $\sim95\%$ of the difference in equivalent width. This extended gas shows little evidence for a fast outflow. If all of it lies outside the wind, the outflow contributes $\sim41\%$ of the total ERIS \oiii\ flux ($0.62\times0.657$). At fixed density and geometry, this reduces the rates at 1.5~pc to $\sim15$--$38\,M_\odot\,\mathrm{yr^{-1}}$. Spatially resolved measurements of the gas density and of the neutral and molecular phases would help establish how much energy the wind transfers to the host \citep{FaucherGiguere2012MNRAS,Hopkins2016MNRAS}.

\subsection{Narrow-line variability and reverberation mapping}
\label{sec:reverb}

The different geometries of the disk and wind imprint distinct delays on their response to continuum variability. The delay of a cloud at radius $r$ and angle $\vartheta$ to the LOS is $\tau=(r/c)(1-\cos\vartheta)$. Gas on the near side of the wind can therefore respond before gas in the disk, even at substantially larger radii. To illustrate this effect, we convolve a short continuum flare with the delay distributions of the three components, retaining the fitted emissivity weights, midplane opacities, and anisotropies in the linear reverberation approximation \citep{Blandford1982ApJ}.

\begin{figure}
\centering
\includegraphics[width=\columnwidth]{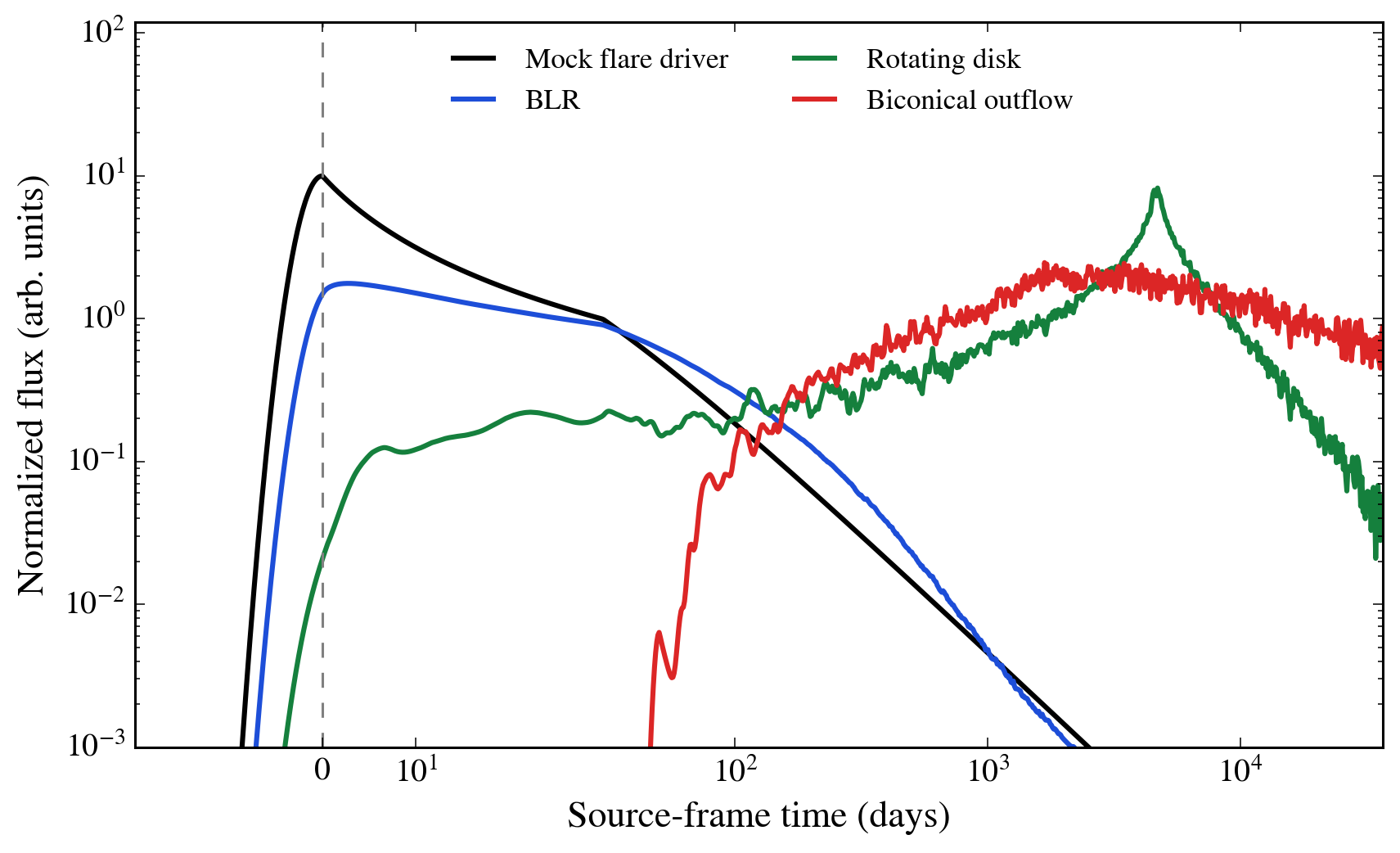}
\caption{Illustrative source-frame line responses to a mock short continuum flare for the adopted three-component model. The black driver follows a 2-day Gaussian rise and a softened $t^{-5/3}$ decay with a 10-day timescale. Blue, green, and red curves display the BLR, rotating disk, and biconical outflow responses. Each component is normalized to the same sampled mean over the 100-yr window, so relative peak amplitudes are illustrative and do not represent line-flux ratios.}
\label{fig:reverb_response}
\end{figure}

In the source frame, the BLR response peaks after 2.8~days (Figure~\ref{fig:reverb_response}). The near side of the wind begins to respond within tens of days. Its response peaks at $\sim4.6$~yr and persists for decades. The rotating disk, despite its smaller mean radius, produces a sharper echo peaking at $\sim12.9$~yr. The relative strengths of the two narrow-line components determine whether both features are discernible in the integrated \oiii\ light curve.

Nearby AGNs exhibit a wide range of narrow-line response times. Secular \oiii\ variations in NGC~5548 imply a compact $1$--$3$~pc emitting zone with a $\sim16$~yr smoothing timescale \citep{Peterson2013ApJ}. In SDSS1335+0728, \oiii\ brightened $\simeq3.6$~yr after optical turn-on \citep{SanchezSaez2024AA,SanchezSaez2026arXiv}. In Mrk~590, \oiii\ faded in tandem with the continuum and broad lines \citep{Denney2014ApJ}. The rapid narrow-Balmer response in 1ES\,1927+654 ($\sim200$~days post-outburst; \citealt{Li2022ApJ}) resembles the early near-side outflow rise in Figure~\ref{fig:reverb_response}, although dynamical evolution and changing ionization conditions also contribute. A short lag can thus reflect the location of the responding gas along the LOS even in an extended NLR.

From spectra of 323 nearby AGNs obtained nearly two decades apart, \citet{Amrutha2026} interpret the broad \hb/\oiii\ ratio as a measure of the current nuclear activity relative to its long-term mean. In J0351$-$1219 the averaging timescale depends on both velocity and aperture. The wind and disk responses peak after $\sim20$ and $\sim55$~yr in the observer frame, respectively. The blue wing, dominated by the approaching wind, should therefore respond earlier than the bulk of the disk emission. Even for constant broad \hb\ flux, the smaller GRAVITY aperture raises $\log\,(\mathrm{H}\beta/[\mathrm{O\,III}])$ by 0.21~dex relative to ERIS (Figure~\ref{fig:gpspec}). Monitoring the blue wing and line core separately through a fixed aperture, with an independent flux calibration, would test whether the compact \oiii\ emission varies on the timescales sampled by two-epoch surveys.

\section{Summary}
\label{sec:sec7}

The impact of a quasar wind on the growth of the BH and its host galaxy depends on how much gas the wind removes from the nucleus and how much energy it deposits in the surrounding interstellar medium. The strong \oiii\ $\lambda5007$ line traces ionized outflows on kiloparsec scales, where the wind may already have swept up a substantial mass of interstellar gas. Isolating the wind close to its origin requires disentangling radial motion from rotation in the gravitational potential of the BH. At $z=3.29764$, both \hb\ and \oiii\ fall within the $K$ band, affording us the opportunity to study the morphology and kinematics of the BLR and inner NLR of J0351$-$1219 simultaneously with VLTI/GRAVITY+.

\begin{enumerate}
\item The red and blue photocenters of \oiii\ are separated by 3.2~pc ($9.7\sigma$), compared with 0.43~pc ($4.2\sigma$) for broad \hb. The \oiii\ emission reaches its largest spatial extent (11.7~pc) on the blue wing, whereas the largest differential phase excursion occurs on the red wing (Sections~\ref{sec:outflow_nlr} and \ref{sec:misaligh}).

\item A rotating disk of mean radius 7.1~pc accounts for most of the photocenter variation across \oiii\ despite contributing only $34\%$ of the nuclear line flux. The remaining $66\%$ originates in a biconical outflow of mean radius 167~pc. Obscuration of the receding cone largely accounts for the blueshift of the line (Section~\ref{sec:composite_nlr}).

\item The mean \oiii\ photocenter lies 0.82~pc west-northwest of the continuum. Isolating the rotating component increases the displacement to 3.81~pc. The accumulation of clouds near apocenter in an eccentric disk ($e\simeq0.49$) can reproduce this offset without shifting the mean velocity (Section~\ref{sec:disk_nature}).

\item The BLR has a mean radius of 0.065~pc, $1.03\pm0.12$~dex smaller than predicted by the local \hb\ radius--luminosity relation. Adopting the inclination of $32.9\pm2.9^\circ$ inferred jointly for the BLR and narrow-line gas, we derive $M_{\rm BH}=1.86^{+0.59}_{-0.45}\times10^8\,M_\odot$ and $L_{\rm bol}/L_{\rm Edd}\simeq18$. The broad \hb\ velocity field favors a substantial outward-streaming component (Section~\ref{sec:sec5}).

\item At 7.1~pc, the posterior-mean circular velocity is nearly Keplerian ($v_{\rm circ}/V_{\rm K}=1.03$, 5th--95th percentiles 1.00--1.41). The dynamical mass of $1.97\times10^8\,M_\odot$ within 10~pc (95th-percentile upper limit $4.0\times10^8\,M_\odot$) precludes a simple outward continuation of a standard accretion disk to the scales traced by \oiii. Even under the 95th-percentile mass limit, for $\alpha=0.1$ and the inferred accretion rate, the gas-pressure branch can extend at most to $\sim0.026$~pc and the radiation-pressure branch to $\sim0.13$~pc (Section~\ref{sec:mdyn}).

\item The inferred outflow velocity declines from $\sim3850\,\mathrm{km\,s^{-1}}$ at 1.34~pc ($\sim3690\,\mathrm{km\,s^{-1}}$ at 1.5~pc) to $\sim960\,\mathrm{km\,s^{-1}}$ at 100~pc. At 1.5~pc, our two prescriptions for converting \oiii\ luminosity to gas mass yield mass outflow rates of $24$--$62\,M_\odot\,\mathrm{yr^{-1}}$ and kinetic powers of $(1.0\text{--}2.7)\times10^{44}\,\mathrm{erg\,s^{-1}}$. If the additional narrow \oiii\ emission in the larger ERIS aperture arises entirely outside the wind, the mass outflow rates decrease to $15$--$38\,M_\odot\,\mathrm{yr^{-1}}$ (Sections~\ref{sec:outflowrate} and \ref{sec:feedback}).

\item Despite its larger mean radius, the wind responds sooner to a continuum flare on account of the short light-travel delay to the near side of the approaching cone. The predicted responses of the wind and disk peak after 4.6 and 12.9~yr, respectively, in the quasar rest frame (Section~\ref{sec:reverb}).
\end{enumerate}

The ionized wind alone may remove as much gas from the central parsecs of J0351$-$1219 as the BH accretes ($32.6\,M_\odot\,\mathrm{yr^{-1}}$). If the two rates are comparable and persist over time, the host galaxy must supply gas to the nucleus at roughly twice the BH accretion rate. Despite the substantial mass loss, the kinetic power we infer for the ionized wind at 1.5~pc amounts to only $\sim0.025$--$0.064\%$ of the bolometric luminosity.

Nearly $40\%$ of the \oiii\ flux measured with ERIS arises outside the GRAVITY aperture, almost entirely in the core of the line. Assigning the velocity of the nuclear wind to this extended gas would substantially overestimate the kinetic power on galactic scales. Comparing the velocity field of the nuclear wind with spatially resolved \oiii\ spectroscopy on larger scales would establish how far the fastest gas extends into the host galaxy. Measurements of the gas density and molecular kinematics over the same region would help determine how efficiently the wind transfers energy to the cold gas reservoir that fuels both star formation and BH growth.

\bibliography{j0351gp}
\bibliographystyle{aa}

\appendix

\section{Forward modeling of the complex visibility}
\label{sec:fitdata}

We calculate the continuum and line emission from all components on a common wavelength grid. We sum their contributions before convolving with the GRAVITY line-spread function and interpolating onto the observed channels.

For each wavelength channel $\lambda$ and projected baseline $(B_u,B_v)$, the interferometric observables derive from the total complex visibility,
\begin{equation}
V_{\rm tot}(\lambda; B_u,B_v) \equiv \frac{\widetilde{I}_{\rm tot}(u,v;\lambda)}{\widetilde{I}_{\rm tot}(0,0;\lambda)} \in \mathbb{C},
\end{equation}
\noindent
where $u(\lambda) = B_u/\lambda$ and $v(\lambda) = B_v/\lambda$ are the spatial frequencies across each of the six projected baselines and $\widetilde{I}$ denotes the Fourier transform of the sky brightness distribution.

Representing the line emission as weighted clouds indexed by $j$ with emissivity weights $w_j$ and sky-plane coordinates $(y_j,z_j)$ at angular-diameter distance $D_A$, the angular offsets are $\theta_{y,j}=y_j/D_A$ and $\theta_{z,j}=z_j/D_A$, yielding the monochromatic phasor
\begin{equation}
\phi_j(\lambda) \equiv \exp\!\Big[-2\pi i \big(u(\lambda)\,\theta_{y,j} + v(\lambda)\,\theta_{z,j}\big)\Big].
\end{equation}

Each cloud carries a Doppler and gravitational shift factor $g_j$ such that its observed wavelength is $\lambda_j = g_j\,\lambda_0$ for line rest wavelength $\lambda_0$. Binning clouds into spectral bins $k$ by $\lambda_j$ yields
\begin{align}
F_{m}(\lambda_k) &= \sum_{j\in k} w_j,\\
\widetilde{F}_{m}(\lambda_k) &= \sum_{j\in k} w_j\,\phi_j(\lambda_k),
\end{align}
\noindent
and the line-only complex visibility
\begin{equation}
V_{m}(\lambda_k) = \frac{\widetilde{F}_{m}(\lambda_k)}{F_{m}(\lambda_k)}.
\end{equation}

Summing the continuum and all line components gives the total flux,
\begin{equation}
F_{\rm tot}(\lambda)=F_c(\lambda)+\sum_{m=1}^{N_{\rm line}} F_m(\lambda),
\label{equ:Ftot}
\end{equation}
\noindent
where $m$ indexes distinct emission lines or blended line components. Dividing Equation~\ref{equ:Ftot} by $F_c$ defines the continuum-normalized spectrum,
\begin{equation}
S(\lambda)\equiv \frac{F_{\rm tot}(\lambda)}{F_c(\lambda)}
=1+f_{\rm tot}(\lambda)
=1+\sum_{m=1}^{N_{\rm line}} f_m(\lambda).
\label{eq:cont_norm_spec}
\end{equation}

Writing $V_c(\lambda)=|V_c(\lambda)|\,e^{i\psi_c(\lambda)}$ and $V_m(\lambda)=|V_m(\lambda)|\,e^{i\psi_m(\lambda)}$, the total complex visibility is the flux-weighted superposition
\begin{equation}
\begin{aligned}
V_{\rm tot}(\lambda) &=
\frac{F_c(\lambda)\,V_c(\lambda)+\sum_{m=1}^{N_{\rm line}} F_m(\lambda)\,V_m(\lambda)}
{F_{\rm tot}(\lambda)} \\
&=
\frac{V_c(\lambda)+\sum_{m=1}^{N_{\rm line}} f_m(\lambda)\,V_m(\lambda)}
{1+f_{\rm tot}(\lambda)}.
\label{eq:Vtot_multiline}
\end{aligned}
\end{equation}
\noindent
This formulation accommodates partially resolved or off-centered continua as well as multiple overlapping emission-line components within the same spectral channel.

Equation~\ref{eq:Vtot_multiline} gives the two interferometric observables that we fit jointly with the spectrum in Equation~\ref{eq:cont_norm_spec}. The continuum-referenced differential phase is
\begin{equation}
\phi_{\rm diff}(\lambda)\equiv
\arg\!\left[V_{\rm tot}(\lambda)\,V_c^*(\lambda)\right],
\label{eq:phi_diff_def}
\end{equation}
\noindent
which we convert to degrees. The continuum-normalized squared visibility is
\begin{equation}
\widetilde{V}^2(\lambda)\equiv \frac{|V_{\rm tot}(\lambda)|^2}{|V_c(\lambda)|^2},
\end{equation}
\noindent
which reduces to $|V_{\rm tot}(\lambda)|^2$ for an unresolved continuum ($|V_c|\simeq1$).

In J0351$-$1219, the $K$-band continuum probes rest-frame $\sim5000$~\angs\ emission dominated by a compact accretion disk \citep{j0351sed} of characteristic size $\sim3\times10^{16}$~cm ($\theta\sim1~\mu$as for a standard thin disk; \citealt{Shakura1973AA}). We therefore adopt an unresolved point-source continuum ($|V_c|=1$ on all baselines) fixed at the phase center ($y_c=z_c=0$), allowing any small astrometric registration offset to be absorbed into $(Y_0,Z_0)$.

\begin{figure*}[t]
\centering
\includegraphics[width=\textwidth]{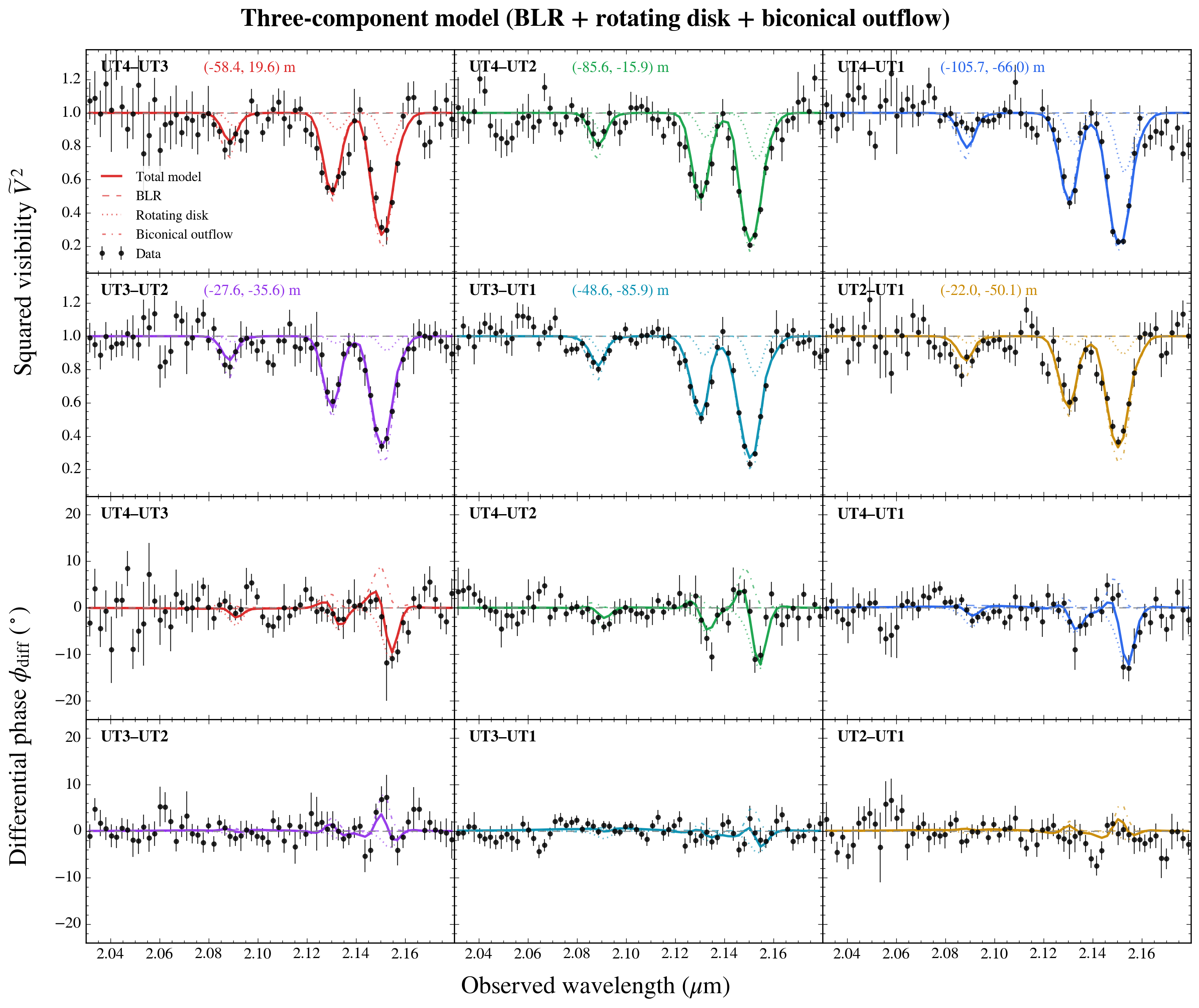}
\caption{Full six-baseline fit comparison for the adopted three-component model (BLR + rotating disk + asymmetric biconical outflow). Top two rows show continuum-normalized squared visibilities $\widetilde{V}^2(\lambda)$ and bottom two rows show differential phases $\phi_{\rm diff}(\lambda)$ with unweighted formal error bars. Black points are the data, solid colored curves show the total model, and dashed, dotted, and dash-dotted curves show the individual BLR, rotating-disk, and biconical-outflow components evaluated separately with the same continuum (Equation~\ref{eq:Vtot_multiline}).}
\label{fig:detail_physical}
\end{figure*}

\begin{figure*}[p]
\centering
\includegraphics[width=\textwidth]{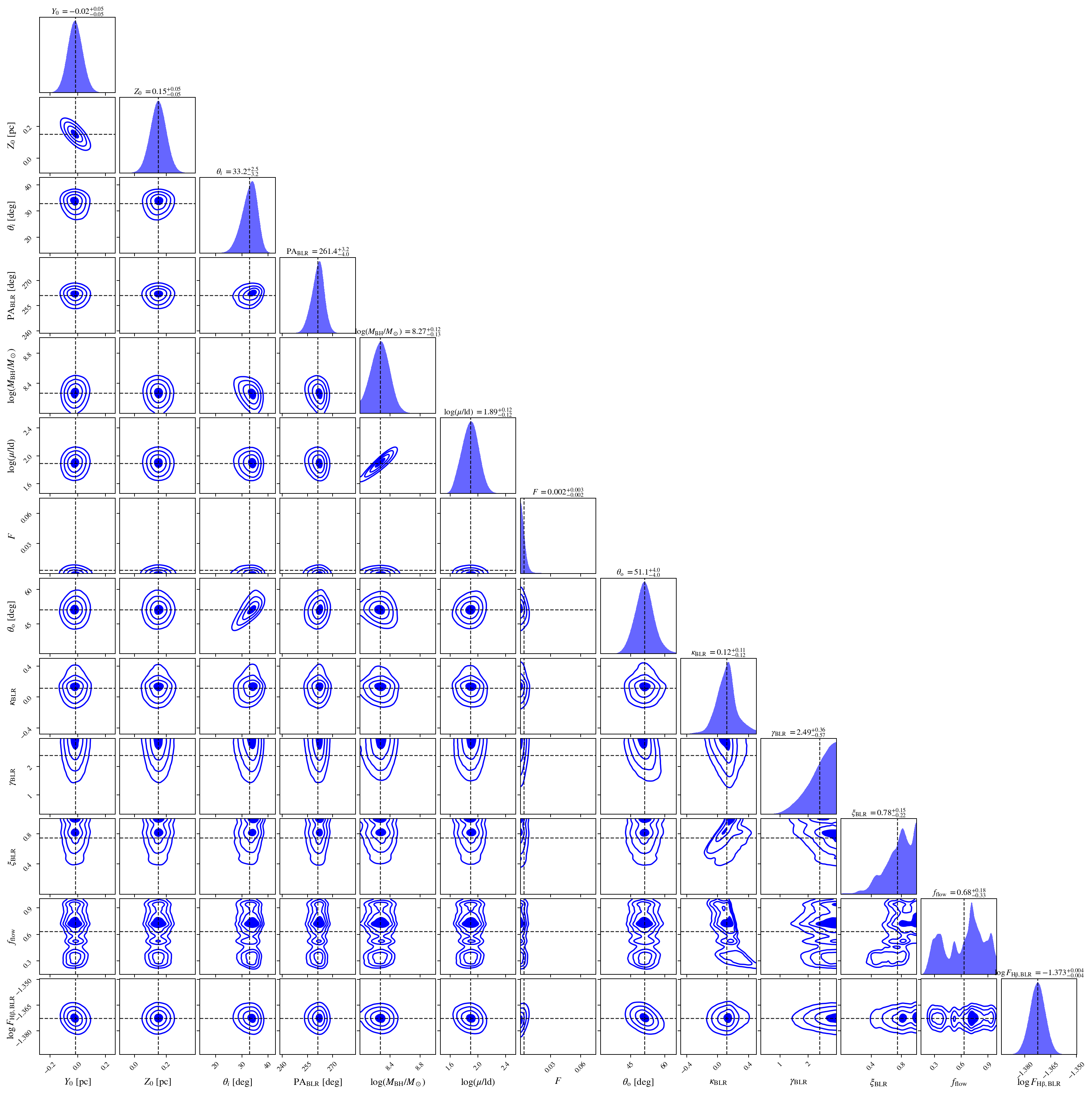}
\caption{Marginal and joint posterior distributions for the 13 BLR and shared nuclear geometry parameters of the adopted three-component model (Table~\ref{tab:physical_model}), extracted from the joint 40-parameter {\tt dynesty} dynamic nested-sampling run (split across Figures~\ref{fig:corner_blr}--\ref{fig:corner_outflow} for readability). Dashed black lines mark the importance-weighted posterior means reported in Table~\ref{tab:physical_model}, and diagonal titles list the 50th, 16th, and 84th percentiles.}
\label{fig:corner_blr}\label{fig:corner}
\end{figure*}

\begin{figure*}[p]
\centering
\includegraphics[width=\textwidth]{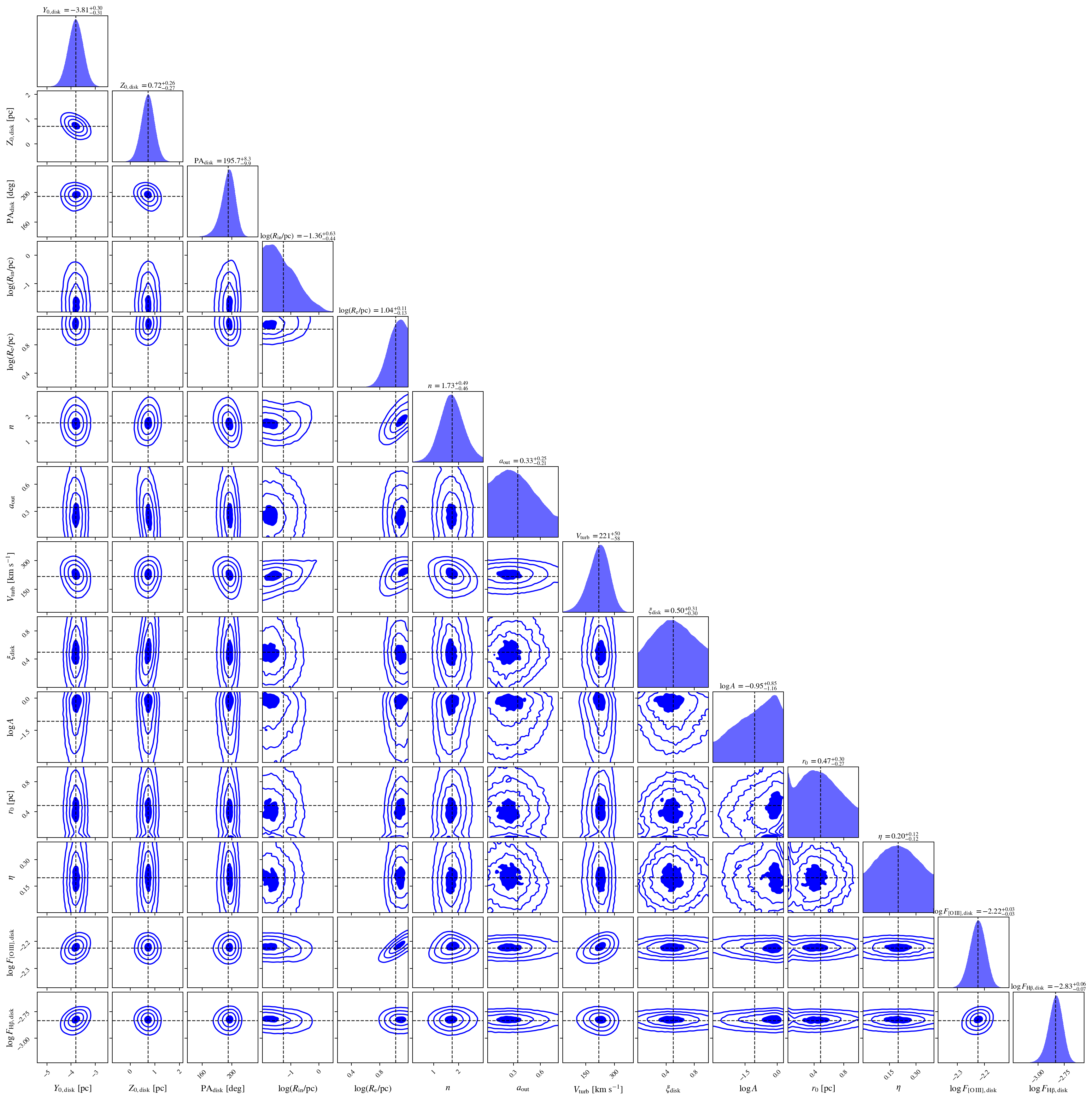}
\caption{Same joint 40-parameter {\tt dynesty} sampling run as Figure~\ref{fig:corner_blr}, displaying the 14 parameters describing the rotating narrow-line disk and extended gravitational potential (Table~\ref{tab:physical_model}).}
\label{fig:corner_disk}
\end{figure*}

\begin{figure*}[p]
\centering
\includegraphics[width=\textwidth]{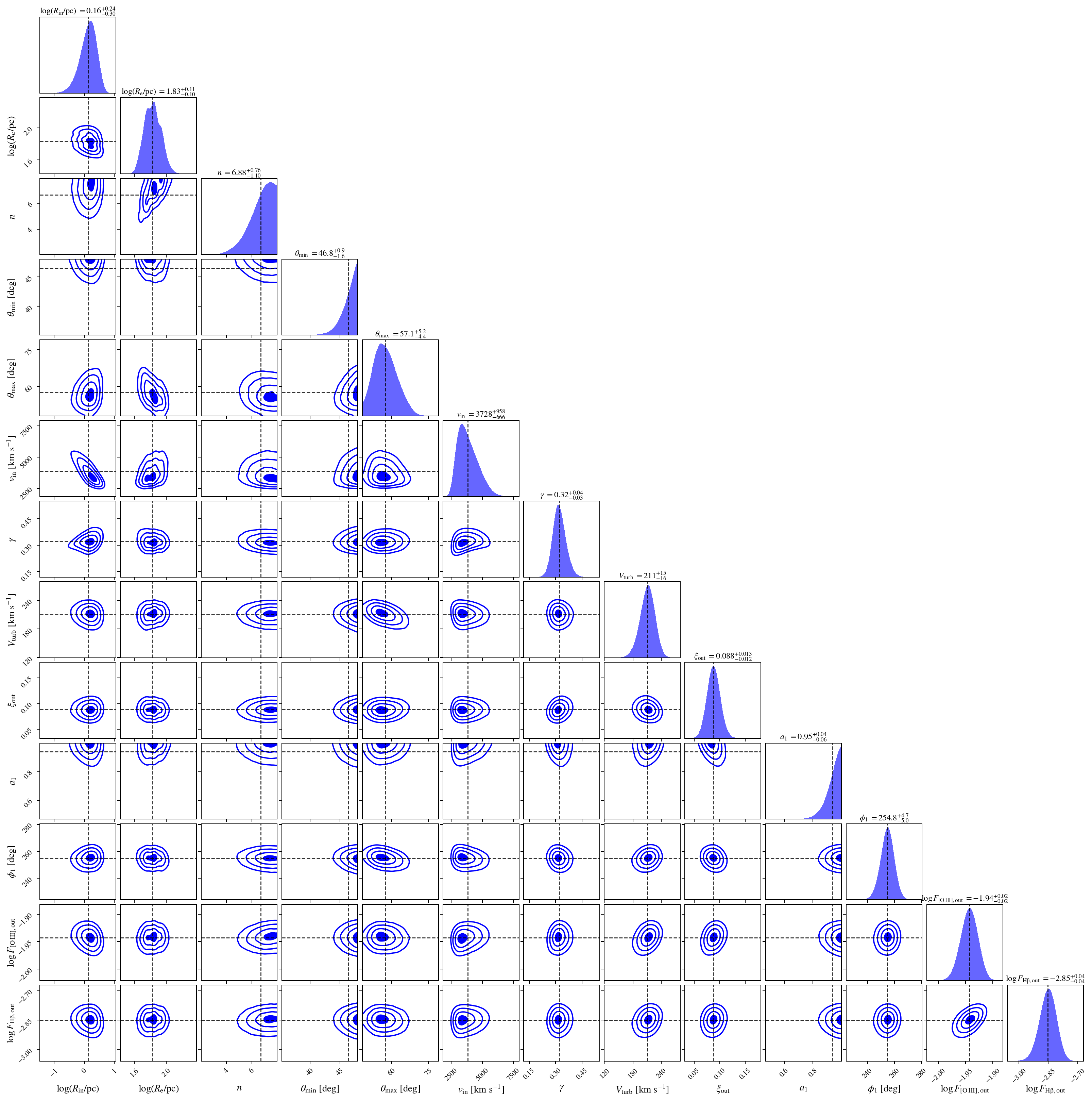}
\caption{Same joint 40-parameter {\tt dynesty} sampling run as Figure~\ref{fig:corner_blr}, displaying the 13 parameters describing the asymmetric biconical outflow (Table~\ref{tab:physical_model}).}
\label{fig:corner_outflow}
\end{figure*}

Figure~\ref{fig:detail_physical} compares the adopted three-component model with the observations on each individual baseline. Figures~\ref{fig:corner_blr}--\ref{fig:corner_outflow} present the marginal and joint posterior distributions for all 40 free parameters in Table~\ref{tab:physical_model}. All three corner plots originate from the same joint {\tt dynesty} dynamic nested-sampling run and are divided into BLR, rotating-disk, and biconical-outflow subsets solely for readability.

\FloatBarrier

\section{Single-component baseline models and per-baseline fits}
\label{app:fullfit}

To test single-component descriptions of the narrow-line emission, we fit each of the following NLR geometries jointly with a CARAMEL-like BLR \citep{Pancoast2014MNRAS} using the optimization procedure in Section~\ref{sec:pfit}.
\begin{enumerate}
\item \textit{Flat rotating disk (RD):} a moderately thick rotating disk ($h\equiv H/R_{\rm e}=0.2$) with a \sersic\ radial profile (Equation~\ref{equ:sersic}), an empirical arctangent rotation curve $V_{\rm rot}(R)=v_0+(2v_c/\pi)\arctan[(R-r_0)/r_t]$ \citep{Courteau1997AJ,Concas2022MNRAS} ($r_0=0$, $r_t=500$~pc fixed), isotropic turbulence $V_{\rm turb}$, and far-side midplane attenuation $\xi$.
\item \textit{Symmetric biconical outflow (BO):} a hollow bicone ($\theta_{\min}\le\theta\le\theta_{\max}$) with a deprojected \sersic\ profile, angular-momentum-conserving rotation (Equation~\ref{equ:vrot}), power-law radial velocity (Equation~\ref{equ:vin}), turbulence $V_{\rm turb}$, and far-cone attenuation $\xi$, without azimuthal asymmetry ($a_1=0$).
\item \textit{Spherical outflow (SO):} an isotropic radial wind sharing the radial emissivity, velocity law, turbulence, and far-side attenuation $\xi$ of the biconical outflow.
\end{enumerate}
In all three single-component benchmarks, the NLR shares $(\theta_i,{\rm PA})$ with the BLR (as well as $M_{\rm BH}$ for BO and SO), fixes $R_{\rm out}=1$~kpc, and allows an unconstrained sky-plane offset $(Y_{0,\rm nlr},Z_{0,\rm nlr})$ relative to the continuum.

\begin{figure*}[t]
\centering
\includegraphics[width=\textwidth]{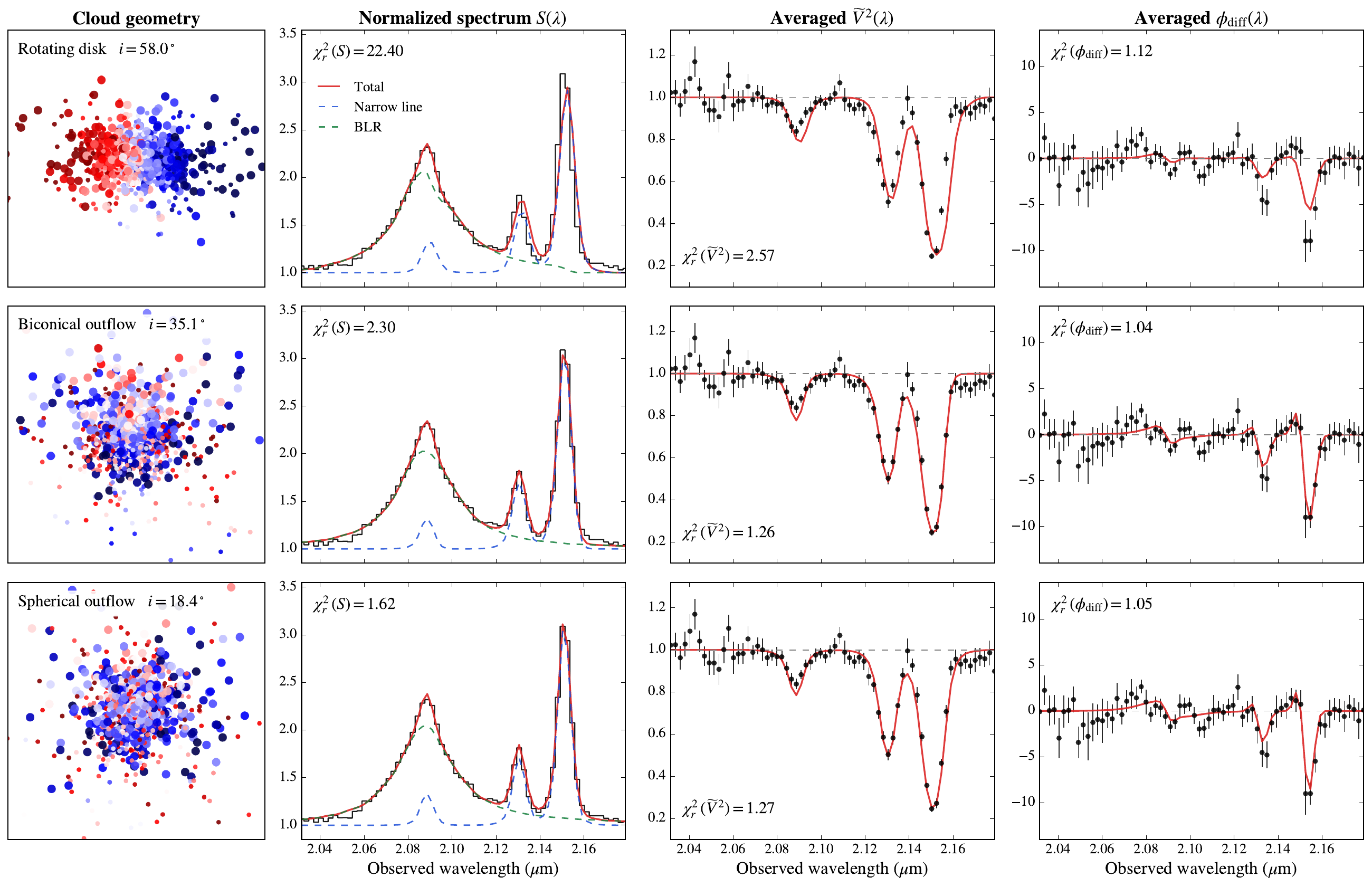}
\caption{Best-fit forward-model comparison for the three single-component narrow-line baselines (top to bottom: rotating disk, biconical outflow, and spherical outflow). Columns show (1) the projected narrow-line cloud distribution in the sky plane $(y,z)$ colored by LOS velocity (blue approaching, red receding) with the inferred inclination $i$ annotated; (2) the continuum-normalized spectrum $S(\lambda)$ (black data, red total model, dashed blue narrow-line and green BLR components); (3) the squared visibility $\widetilde{V}^2(\lambda)$ averaged over the four longest baselines; and (4) the differential phase $\phi_{\rm diff}(\lambda)$ averaged over the same baselines with unweighted formal errors. Annotated reduced $\chi_r^2$ values are evaluated after restoring the differential-phase error weight to unity.}
\label{fig:models}
\end{figure*}

\begin{figure*}[t]
\centering
\includegraphics[width=\textwidth]{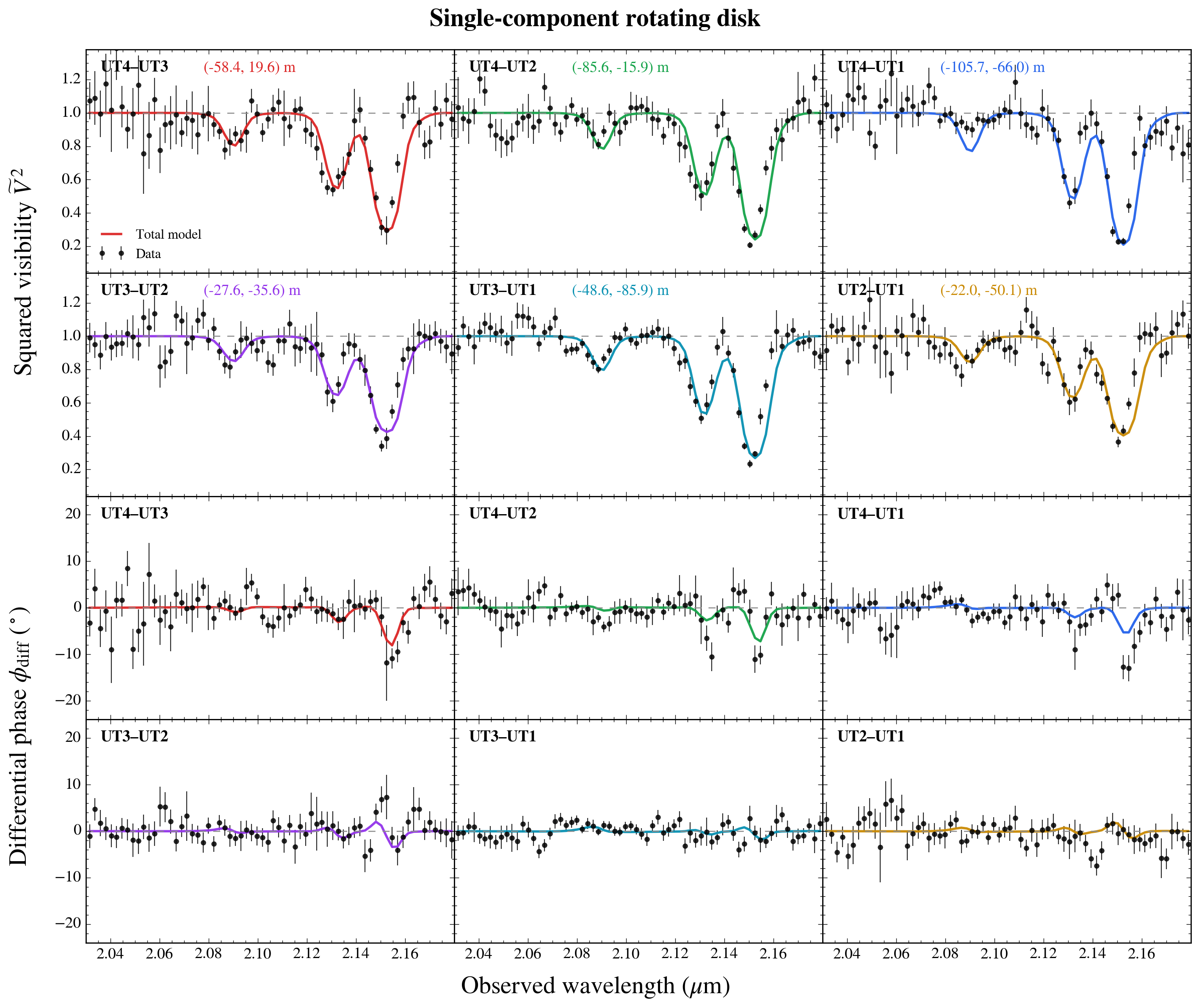}
\caption{Full six-baseline fit comparison for the single-component rotating-disk baseline model. Top panels show $\widetilde{V}^2(\lambda)$ and bottom panels show $\phi_{\rm diff}(\lambda)$ with unweighted formal error bars (black points) and best-fit model curves (colored solid lines).}
\label{fig:detail_disky}
\end{figure*}

\begin{figure*}[t]
\centering
\includegraphics[width=\textwidth]{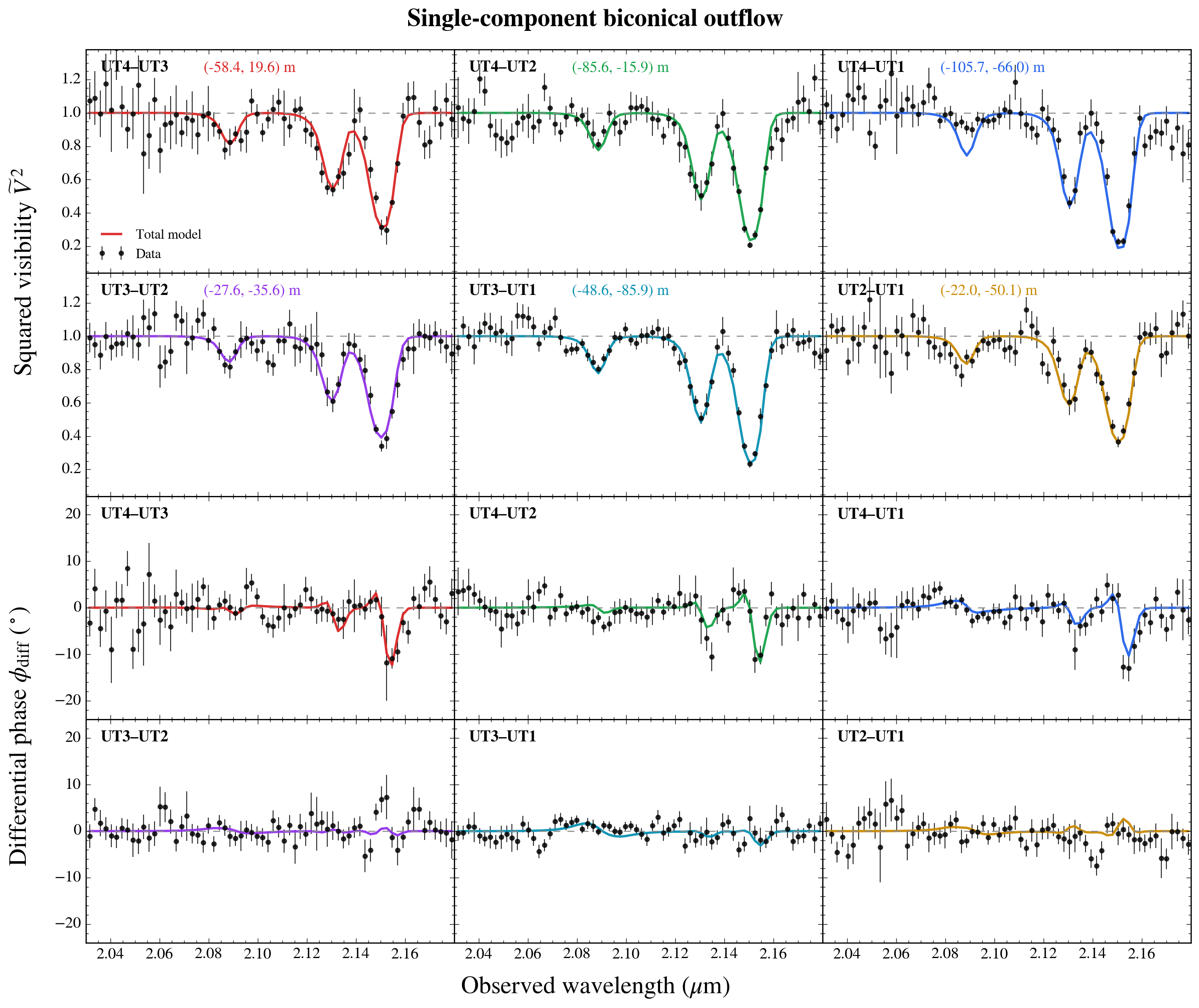}
\caption{Same as Figure~\ref{fig:detail_disky}, but for the single-component biconical-outflow baseline model.}
\label{fig:detail_outflow}
\end{figure*}

\begin{figure*}[t]
\centering
\includegraphics[width=\textwidth]{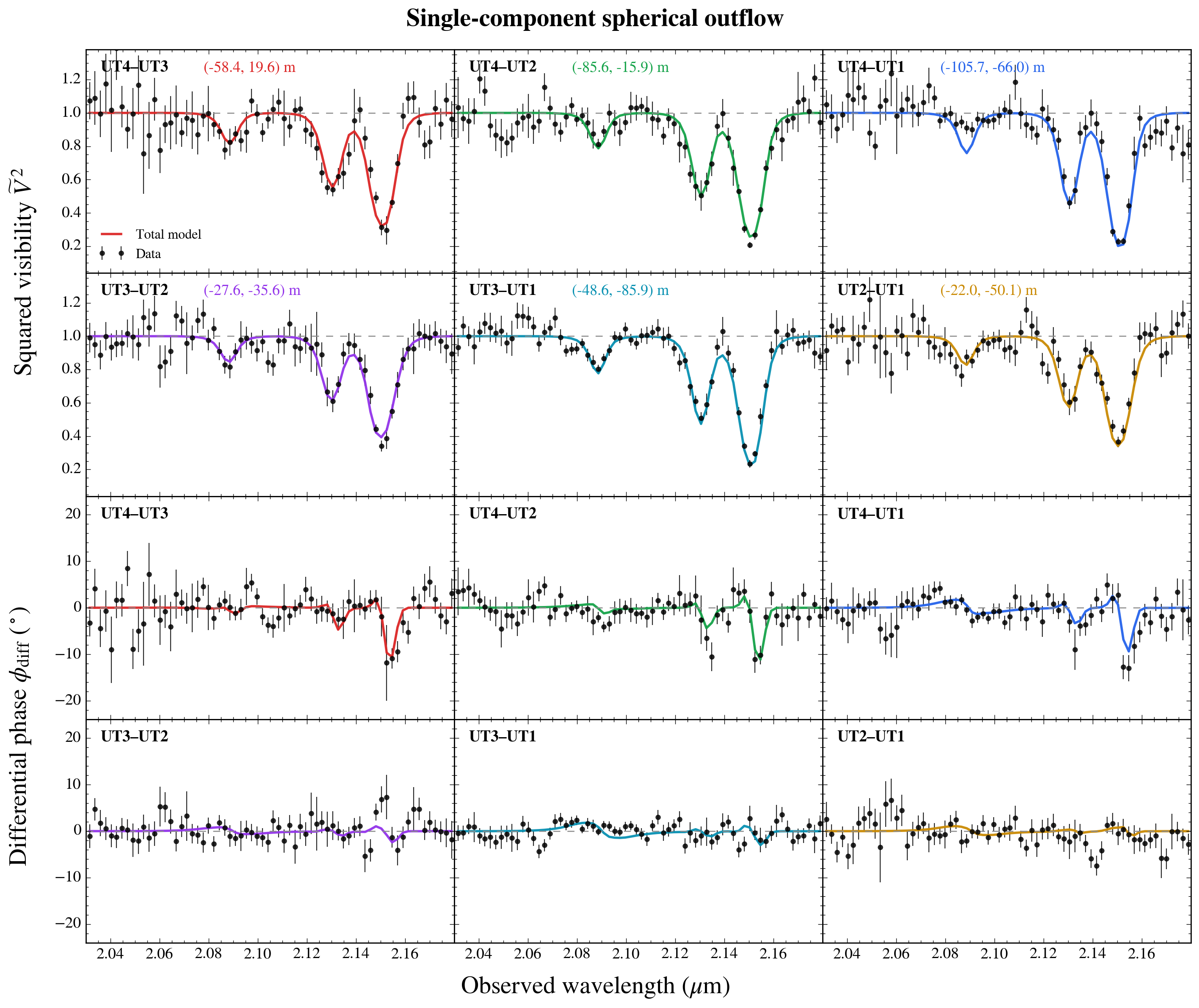}
\caption{Same as Figure~\ref{fig:detail_disky}, but for the single-component spherical-outflow baseline model.}
\label{fig:detail_sphere}
\end{figure*}

Table~\ref{tab:single_comp} compares the fits using the original phase uncertainties. Figure~\ref{fig:models} shows the geometry, spectrum, and mean observables on the four longest baselines for each single-component model. Figures~\ref{fig:detail_disky}--\ref{fig:detail_sphere} compare the three single-component models with the individual baselines (the corresponding per-baseline comparison for the adopted three-component model is presented in Figure~\ref{fig:detail_physical}).

The rotating disk alone gives the poorest fit ($\chi^2_\nu=3.52$), primarily because it fails to reproduce the blueshifted \oiii\ profile and the blueward displacement of the visibility minimum (Figure~\ref{fig:oiii_np_size}). The biconical and spherical outflows improve the fit ($\chi^2_\nu=1.28$ and 1.23, respectively), but their centers lie 2.3 and 14.5~pc from the nucleus. Both leave larger residuals in the squared visibilities and in the differential phases across \oiii\ and broad \hb\ than the three-component model ($\chi^2_\nu=1.19$). Including a compact rotating disk allows the wind to remain centered on the BH while accounting for the west-northwest \oiii\ displacement.

\begin{table*}[t]
\caption{Best-fit parameters and unweighted-DF goodness-of-fit comparison between the single-component narrow-line baseline models and the adopted three-component model.}
\label{tab:single_comp}
\centering
\scriptsize
\setlength{\tabcolsep}{3.5pt}
\renewcommand{\arraystretch}{1.25}
\resizebox{\textwidth}{!}{%
\begin{tabular}{lccccccccccccccc}
\hline\hline
Model & $\log M_{\rm BH}$ & $\log \mu$ & $\theta_i$ & PA & $Y_{0,\rm nlr}$ & $Z_{0,\rm nlr}$ & $\log R_{\rm in}$ & $\log R_{\rm e}$ & $n$ & $V_{\rm turb}$ & $R_{\rm mean}^{\rm [O\,III]}$ & $\chi^2_r(S)$ & $\chi^2_r(\widetilde{V}^2)$ & $\chi^2_r(\phi)$ & $\chi^2_\nu$ ($\chi^2_{\phi,\rm [O\,III]}$)\\
 & ($M_\odot$) & (ld) & (deg) & (deg) & (pc) & (pc) & (pc) & (pc) &  & (km\,s$^{-1}$) & (pc) & (68) & (408) & (408) & (tot dof) \\
\hline
Rotating disk (RD) & 8.48 & 2.51 & 58.0 & 186.0 & $-3.13$ & $-2.55$ & $-1.82$ & 1.48 & 4.67 & 350 & 72.5 & 22.40 & 2.57 & 1.12 & 3.52 (209.1) \\
Biconical outflow (BO) & 9.01 & 2.81 & 35.1 & 176.4 & $-2.15$ & $-0.77$ & 0.44 & 1.14 & 7.49 & 219 & 75.7 & 2.30 & 1.26 & 1.04 & 1.28 (179.1) \\
Spherical outflow (SO) & 9.44 & 2.69 & 18.4 & 185.5 & $-14.28$ & $-2.41$ & 0.47 & 1.23 & 5.54 & 85 & 70.5 & 1.62 & 1.27 & 1.05 & 1.23 (180.2) \\
\hline
3-component (adopted) & 8.27 & 1.89 & 32.9 & 261.2/194.8 & $-3.81$/$-0.02$ & $0.72$/$0.15$ & $-1.27$/$+0.13$ & 1.02/1.83 & 1.74/6.71 & 218/211 & 111.9 & 1.91 & 1.15 & 0.98 & 1.19 (163.6) \\
\hline
\end{tabular}}
\tablefoot{Single-component baseline fits (RD, BO, SO) were optimized with multi-start CMA-ES (180 independent starting points) allowing an unconstrained sky-plane offset $(Y_{0,\rm nlr},Z_{0,\rm nlr})$ for the narrow-line component. Additional single-component parameters: RD has $v_0=76$~km\,s$^{-1}$, $v_c=4312$~km\,s$^{-1}$, $\xi=1.3\times10^{-4}$; BO has $v_{\rm in}=102$~km\,s$^{-1}$, $\gamma=-0.61$, $\theta_{\min}=35.2^\circ$, $\theta_{\max}=79.9^\circ$, $\xi=0.008$; SO has $v_{\rm in}=151$~km\,s$^{-1}$, $\gamma=-0.54$, $\xi=0.231$. For the adopted three-component model (bottom row; full parameters and {\tt dynesty} $1\sigma$ uncertainties in Table~\ref{tab:physical_model}), pairs denote rotating disk / biconical outflow values (for PA, $\mathrm{PA}_{\rm BLR}=\mathrm{PA}_{\rm out}$ / $\mathrm{PA}_{\rm disk}$). All $\chi^2$ values are evaluated uniformly on the identical 884-point data set after restoring the differential-phase error weight to unity (undoing the 0.7 scaling); global degrees of freedom are 860 (RD, SO), 858 (BO), and 844 (adopted 3-component). Parenthetical values in the last column give $\chi^2_{\phi,\rm [O\,III]}$ summed over 2.115--2.175~$\mu$m; across the \hb\ phase window (2.05--2.115~$\mu$m), the adopted model achieves $\chi^2_{\phi,\rm H\beta}=183.8$ (vs.\ $193.8$ for RD, $190.0$ for BO, and $194.1$ for SO).}
\end{table*}

\end{document}